\documentclass[11pt,a4paper]{oxarticle}
\pdfoutput=1

\usepackage{xcolor}
\usepackage{graphicx, float, array, xspace, amscd, amsthm, amssymb, latexsym, longtable, bbm, fancyhdr,slashed,pifont}
\usepackage[letterpaper, body={6.5in, 9.25in}, top=1.0in, left=1.5in]{geometry}
\usepackage[bbgreekl]{mathbbol}
\usepackage[utf8]{inputenc}
\usepackage[sort&compress, comma, square, numbers]{natbib}
\usepackage[resetlabels]{multibib} 
\newcites{other}{Other Work Not Included Here}
\usepackage{braket}
\usepackage{multirow}
\usepackage{subfig}
\usepackage{bm}
\usepackage{hyperref}
\usepackage{tikz}
\usepackage{tikz-cd}
\usepackage{amsmath}
\usepackage{mathtools}

\usepackage{mathrsfs}
\usepackage[mathscr]{euscript}

\usepackage{youngtab}

\usepackage{changepage}

\usepackage{xspace}

\usepackage{tabularx, caption, boldline}
\usepackage{graphicx}
\usepackage{cellspace}
\DeclareSymbolFontAlphabet{\mathbb}{AMSb}
\DeclareSymbolFontAlphabet{\mathbbl}{bbold}

\usepackage{booktabs}
\usepackage{pgfplotstable}
\usepackage{comment}
\usepackage{adjustbox}

\let\SS=\S 

\DeclareFontFamily{OT1}{pzc}{}
\DeclareFontShape{OT1}{pzc}{m}{it}{<-> s * [1.200] pzcmi7t}{}
\DeclareMathAlphabet{\mathpzc}{OT1}{pzc}{m}{it}

\newcommand{\cL}{\mathcal{L}}

\newcommand{\cO}{\mathcal{O}}

\DeclareFontFamily{U}{bbold}{}
\DeclareFontShape{U}{bbold}{m}{n}
{  <-5.5> s*[1.05] bbold5
	<5.5-6.5> s*[1.05] bbold6
	<6.5-7.5> s*[1.05] bbold7
	<7.5-8.5> s*[1.05] bbold8
	<8.5-9.5> s*[1.05] bbold9
	<9.5-11.5> s*[1.05] bbold10
	<11.5-16> s*[1.05] bbold12
	<16-> s*[1.05] bbold17
}{}

\font\eightrm=cmr8 at 8pt
\font\csc=cmcsc10

\newcommand{\beq}{\begin{equation}}
\newcommand{\eeq}{\end{equation}}
\newcommand{\beqnn}{\begin{equation*}}
\newcommand{\eeqnn}{\end{equation*}}
\newcommand{\bea}{\begin{eqnarray}}
\newcommand{\eea}{\end{eqnarray}}
\newcommand{\bean}{\begin{eqnarray*}}
	\newcommand{\eean}{\end{eqnarray*}}

\newcommand{\sref}[1]{\SS\ref{#1}}

\newcommand{\defineas}{\buildrel\rm def\over =}

\newcommand{\ii}{\text{i}}

\newcommand{\place}[3]{\vbox to0pt{\kern-\parskip\kern-7pt
		\kern-#2truein\hbox{\kern#1truein #3}
		\vss}\nointerlineskip}

\DeclareFontFamily{U}{wncy}{}
\DeclareFontShape{U}{wncy}{m}{n}{<->wncyr10}{}
\DeclareSymbolFont{mcy}{U}{wncy}{m}{n}
\DeclareMathSymbol{\sha}{\mathord}{mcy}{"58}

\newcommand{\1}{\mathbf{1}}

\newcommand{\cicy}[2]{\begin{matrix} #1\end{matrix}\!\left[\begin{matrix}#2 \end{matrix}\right]}

\makeatletter
\g@addto@macro\bfseries{\boldmath}

\def\blindfootnote{\xdef\@thefnmark{}\@footnotetext}
\makeatother

\renewcommand{\baselinestretch}{1.1}
\numberwithin{equation}{section}
\def\cL{\mathcal{L}}

\def\cO{\mathcal{O}}

\def\mP{\mathbb{P}}
\def\mQ{\mathbb{Q}}

\def\mZ{\mathbb{Z}}

\begin{document}

\newcommand{\hooklongrightarrow}{\lhook\joinrel\longrightarrow}
\newcommand{\hooklongleftarrow}{\longleftarrow\joinrel\rhook}

\newcommand{\MY}{\text{\rotatebox[x=0mm, y=1.25mm]{180}{\reflectbox{$Y$}}}}

\newcommand{\cGamma}{\text{\rotatebox[x=0mm, y=1.25mm]{180}{\reflectbox{$\cL$}}}}

\newcommand{\Qeq}{\;\stackrel{\mathclap{\normalfont\mbox{?}}}{=}\;}
\newcommand{\QQQeq}{\;\stackrel{\mathclap{\normalfont\mbox{???}}}{=}\;}

%


\thispagestyle{empty}      
\begin{center}
\null\vskip0.1in
{\Huge MSW invariants for a determinantal\\[5pt] Calabi-Yau threefold}\\[15pt]
\vskip1cm
{}
{\csc 
Joseph McGovern and Emanuel Scheidegger\\[2cm]
}
\blindfootnote{
mcgovernjv@gmail.com\hfill esche@bicmr.pku.edu.cn}

{Beijing International Center for Mathematical Research, Peking University, China}
\vskip100pt
{\bf Abstract }
\end{center}
\vskip-7pt
\begin{minipage}{\textwidth}
\baselineskip=15pt
\noindent
\vskip10pt
We compute a modular generating series of Abelian D4D2D0 indices for a determinantal Calabi-Yau threefold, for which the mirror Picard-Fuchs operator is non-hypergeometric. We make several checks on the modularity predictions. In order to reach a high enough genus in the explicit Gopakumar-Vafa expansion, we must incorporate boundary data associated to the operator's second point of Maximal Unipotent Monodromy. To obtain this boundary data, we associate to this second MUM point a singular double cover of a singular Fano threefold, which can be treated along the lines of recent developments for topological strings probing noncommutative resolutions.

\vspace*{10pt}
\end{minipage}
\clearpage


\thispagestyle{empty}  
{\baselineskip=10pt
	\tableofcontents} 
	
\clearpage


\setcounter{page}{1}
\renewcommand{\baselinestretch}{1.1}

\section{Introduction, and the determinantal threefold $\widetilde{Y}_{S}$}
\vskip-15pt
This article explores how a 1-parameter Gauged Linear Sigma Model, originally written down by Hori and Knapp in their investigations of strongly coupled GLSM phases \cite{Hori:2013gga}, is well-worth revisiting in light of recent developments in the enumerative geometry of Calabi-Yau threefolds. 

The Hori-Knapp model has two phases, both being of interest. Our main interest lies in microstate counting for supersymmetric black holes in Calabi-Yau superstring compactifications and the connection to wall-crossing formulae for Donaldson-Thomas invariants, as explored in \cite{Alexandrov:2023zjb,Alexandrov:2023ltz}. 

Let us begin with the following geometric description. In one phase ($r\ll0$ in the notation of \cite{Hori:2013gga}), the theory flows to a nonlinear sigma model probing a smooth Calabi-Yau threefold $\widetilde{Y}_{S}$. This threefold is a smooth double cover of a singular determinantal variety $Y_{S}\subset\mathbb{W}\mathbb{P}^{4}_{11222}$. This singular $Y_{S}$ is defined as the locus where the determinant of a $4\times4$ matrix $S(p)$ vanishes, where each entry $S^{ij}(p)$ is a quasihomogeneous polynomial of degree-2 in the coordinates $[p^{1}:p^{2}:p^{3}:p^{4}:p^{5}]$ of $\mathbb{W}\mathbb{P}^{4}_{11222}$. There are two disjoint curves of $A_{1}$ singularities on $Y_{S}$ --- the rank-2 locus of $S(p)$ and the intersection of $Y_{S}$ with the identification singularities of $\mathbb{W}\mathbb{P}^{4}_{11222}$ --- but these are unfolded by the double cover such that $\widetilde{Y}_{S}$ is smooth. The classical topological data of $\widetilde{Y}_{S}$ is 
\begin{equation}\label{eq:YS_data}
\kappa_{111}\equiv\int_{\widetilde{Y}_{S}}e_{1}\wedge e_{1} \wedge e_{1}=2,\quad \left(c_{2}\right)_{1}\equiv\int_{\widetilde{Y}_{S}}c_{2}\left(\widetilde{Y}_{S}\right)\wedge e_{1}=20,\quad h^{11}=1,\quad h^{21}=23,
\end{equation}
where we denote the generator of $H^{2}\left(\widetilde{Y}_{S},\mathbb{Z}\right)$ by $e_{1}$. The Picard-Fuchs operator for $\widetilde{Y}_{S}$'s mirror was found in \cite{Hori:2013gga}, using sphere partition function techniques \cite{Jockers:2012dk}. They find the operator with AESZ \cite{aeszpaper} label 211, displayed\footnote{We have changed sign compared to \cite{Hori:2013gga,aeszpaper}, with $\varphi_{(\text{This paper})}=-z_{(\text{Hori--Knapp})}$, since we find this necessary to obtain integral genus 2 GV invariants.} with its Riemann symbol:\\
\begin{minipage}{0.45\textwidth}
\begin{equation}\notag\begin{aligned}
\mathcal{L}^{211}\;=\;&(1 - 1280 \varphi)^2 (1 - 8704 \varphi + 65536 \varphi^2)\theta^{4}\\[5pt]&-512 \varphi (1 - 1280 \varphi) (29 - 512 \varphi + 327680 \varphi^2)\theta^{3}\\[5pt]
&-192\varphi(51 + 34816 \varphi - 1638400 \varphi^2 - 838860800 \varphi^3)\theta^{2}\\[5pt]
&-64\varphi(37 + 62208 \varphi + 1966080 \varphi^2 - 838860800 \varphi^3)\theta\\[5pt]
&-16\varphi(13 + 30976 \varphi + 2293760 \varphi^2 - 419430400 \varphi^3).
\end{aligned}\end{equation}
\end{minipage}
\begin{minipage}{0.45\textwidth}
\begin{equation}\label{eq:aesz211}
\phantom{Baba Baba Booey??}\begin{array}{c|c|c|c|c}
0 &\frac{1}{1280}& \frac{17-12\sqrt{2}}{256} & \frac{17+12\sqrt{2}}{256} & \infty\\\hline
0 & 0 & 0 & 0 & 1/2 \\
0 & 1 & 1 & 1 & 1/2 \\
0 & 3 & 1 & 1 & 1/2 \\
0 & 4 & 2 & 2 & 1/2 \\
\end{array}
\end{equation}
\end{minipage}

The new development we report on is that it is possible to compute a modular generating function of rank-0 Maldacena--Strominger--Witten invariants \cite{Maldacena:1997de,Gaiotto:2006wm,Gaiotto:2007cd,Alexandrov:2012au}, for a single unit of D4 charge, for $\widetilde{Y}_{S}$. This is allowed by using the explicit formulae and GV/DT approach pioneered in \cite{Alexandrov:2023zjb} (with informing work \cite{Alexandrov:2022pgd} and a review in \cite{Alexandrov:2025sig}), and our new result for $\widetilde{Y}_{S}$ allows for this approach to be subjected to a handful of new tests (which are all passed without discrepancy). 

The MSW invariants can be computed using the wall-crossing formulae given in \cite{Alexandrov:2023zjb}. From their M-theory origins \cite{Maldacena:1997de,Gaiotto:2006wm} they possess a conjectural modularity property. Mathematically, this is a surprising prediction from physics. By computing MSW invariants in new examples, the wall-crossing formulae can be used to test this modularity conjecture. The non-hypergeometric cases studied in \cite{McGovern:2024kno} were not under sufficient control for any checks to be made after the modular generating function of MSW invariants was fixed, and our AESZ211 computation allows for new tests in a non-hypergeometric example.

These integer-valued MSW invariants $\Omega_{1,\mu}(\Delta_{\mu}-n)$ are conjecturally encoded in the two components of a vector valued modular form $h_{1,\mu}=\sum_{n\geq0}\Omega_{1,\mu}(\Delta_{\mu}-n)\text{q}^{-\Delta_{\mu}+n}$. With $\text{q}=\text{e}^{2\pi\text{i}\tau}$, we determine the components of the modular form $h_{1,\mu}(\tau)$ to be as follows, please see \eqref{eq:h1closed} for a closed form.
\begin{equation}\label{eq:h1intro}\begin{aligned}
h_{1,1}(\tau)&=\underline{-2}\text{q}^{-11/12}+328\text{q}^{1/12}+173306 \text{q}^{13/12}+8884920\text{q}^{25/12}+219092726\text{q}^{37/12}+...\,,\\[5pt]
h_{1,2}(\tau)&=\underline{80}\text{q}^{-1/6}+53984 \text{q}^{5/6}+3630304\text{q}^{11/6}+103073600\text{q}^{17/6}+1822479984\text{q}^{23/6}+...\,.
\end{aligned}\end{equation}
Any two terms fix the full modular form, which belongs to a two-dimensional space of modular forms with the $\text{SL}(2,\mathbb{Z})$ transformation law predicted by M-theory \cite{Gaiotto:2006wm}. The conjectured modularity then fixes all the other Abelian MSW invariants. Computing the two polar MSW invariants (underlined above) is one aspect of this paper. That task completed, it is possible to test the conjectured modularity by computing further MSW invariants and comparing to the above modular form. We do this with a recomputation of the numbers $328$, $53984$, and $363030$. 

In order to obtain this modularity result, we first need to compute Gopakumar-Vafa invariants \cite{Gopakumar:1998ii,Gopakumar:1998jq} (which at genus 0 equal the instanton numbers of \cite{Candelas:1990rm}) for $\widetilde{Y}_{S}$ to a sufficiently high genus. In fact, determining $h_{1,\mu}(\tau)$ by the methods of \cite{Alexandrov:2023zjb} requires knowledge of a nonzero genus 9 invariant, and making any additional checks on $h_{1,\mu}(\tau)$ requires higher genera still.

Recall that in the solution approach to topological string theory, based on first solving the holomorphic anomaly equations \cite{Bershadsky:1993ta,Bershadsky:1993cx} (with massive simplification from \cite{Yamaguchi:2004bt,Alim:2007qj}) and then supplementing them with boundary conditions that constrain the holomorphic ambiguity \cite{Huang:2006hq,Hosono:2007vf}, one should think of `boundary conditions coming from each singularity' of $\mathcal{L}^{211}$. We assume regularity of the topological string free energy at $\varphi=\infty$, which is true for points where the Riemann symbol has four equal indices (see \cite[\S4.2]{Huang:2006hq}). With no other boundary information from the singularity $\varphi=\infty$, we can only obtain GV invariants for $\widetilde{Y}_{S}$ up to genus 2 using conditions from all remaining singularities. This is woefully insufficient for the MSW purposes, so we seek further conditions from $\varphi=\infty$.

The geometrical interpretation of $\varphi=\infty$ was not fully worked out in \cite{Hori:2013gga}, our followup depends on more recent results built up in \cite{Schimannek:2021pau,Katz:2022lyl,Katz:2023zan,Schimannek:2025cok} not available to those authors at the time. In investigating $\varphi=\infty$, we find a double cover of a \textit{singular} Fano threefold (This Fano has 8 $\mathbb{Z}_{2}$ quotient singularities), branched along a determinantal locus (which has 10 distinct nodal singularities). The double covering, in a surprise to us, eliminates the quotient singularities even though they are not on the branching locus. The 10 nodes remain, and the geometry attached to $\varphi=\infty$ can be understood as a noncommutative resolution (in the sense of \cite{Katz:2022lyl}) of a singular double cover of a singular Fano threefold (as opposed to a smooth Fano threefold). We deal with the quotient singularities on the Fano by appealing to the results of \cite{Sano:1995ab,Lee:2019ab}: they get unfolded by the double covering even though they do not lie on the determinantal locus.

A set of GV invariants for the AESZ operator 211/210 (related by coordinate transform) has already appeared in \cite[Appendix C]{Katz:2022lyl}, along with an account of a singular double cover phase. This is a distinct computation to ours, with different integral structures being used. In \cite{Hori:2013gga} there were two distinct models with mirror PF system AESZ211/210, one for the then-new threefold $\widetilde{Y}_{S}$ and another for a threefold studied by Kanazawa \cite{Kanazawa:2012xya}, with the latter being analysed in \cite{Katz:2022lyl}. This appears to be an example of the ``smooth cousin" phenomenon of \cite{Katz:2023zan}, whereby distinct Calabi-Yau models can have the same mirror Picard-Fuchs system. This is our best comment on the observation in \cite[\S4.3]{Hori:2013gga} that two different models gave the same differential operator: it appears to be a relationship between models that is similar to the smooth cousins observed in \cite{Katz:2023zan}.

\newpage
\section{Exploring the threefold dual to $\widetilde{Y}_{S}$}\label{sect:dual}
\subsection{The gauged linear sigma model}
\vskip-10pt
Hori and Knapp provide the following gauge theory description of $\widetilde{Y}_{S}$ \cite[\S4]{Hori:2013gga}, using a 2d GLSM \cite{Witten:1993yc} with gauge group $\frac{O(2)\times U(1)}{(\pm1,\pm1)}$. Informing work on strongly coupled GLSM phases appeared in \cite{Hori:2006dk,Hori:2011pd}. The matter content is:

$\circ$ Four $O(2)$ doublets $x_{j}$ with $U(1)$ charge $+1$.

$\circ$ Two $O(2)$ singlets $p^{1},p^{2}$ with $U(1)$ charge $-1$.

$\circ$ Three $O(2)$ singlets with $U(1)$ charge $-2$.

This information can be collected into the following GLSM matrix:
\begin{equation}
\begin{array}{c|cccccccccc}
       & x_{1} & x_{2} & x_{3} & x_{4} & p^{1} & p^{2} & p^{3} & p^{4}  & p^{5} & \text{F.I.}\\\hline
U(1)   & 1     & 1     & 1     &  1    & -1    & -1    & -2    & -2     & -2    & r\\
O(2)   & \Box  & \Box  & \Box  & \Box  & \text{triv.}    & \text{triv.}    & \text{triv.}    & \text{triv.}     & \text{triv.}    & 0 
\end{array}
\end{equation} 
There is a single Fayet-Iliopoulos parameter associated to the $U(1)$ factor of the gauge group. The interactions are determined by the superpotential
\begin{equation}
W=\sum_{i,j=1}^{4}S^{ij}(p)x_{i}^{\text{T}}\cdot x_{j},
\end{equation}
where the polynomials $S^{ij}(p)$ are quadratic in $p^{1},p^{2}$ and linear in $p^{3},p^{4},p^{5}$.

The two phases of the model, respectively $r\ll0$ and $r\gg0$, are analysed in \cite{Hori:2013gga}. The threefold $\widetilde{Y}_{S}$ arises as the target space for the low-energy NLSM in the $r\ll0$ phase. Already this is quite nontrivial. In this phase the combined F and D terms force the doublets $x_{j}$ to vanish, leaving the $p$-fields which furnish the weighted projective space $\mathbb{W}\mathbb{P}_{11222}^{4}$. This breaks the $U(1)$ factor of the gauge group, but the entire $O(2)$ is unbroken. An intermediate effective theory, given by a fibration of $O(2)$ gauge theories over $\mathbb{W}\mathbb{P}^{4}_{11222}$ with complex masses $S^{ij}(\langle p \rangle)$, is considered. Over a generic point in $\mathbb{W}\mathbb{P}^{4}_{11222}$ this fibre theory has no massless fields and no zero-energy ground state.

The singular threefold $Y_{S}$ is the locus in this weighted projective space where the effective mass matrix $S^{ij}(\langle p \rangle)$ has a vanishing determinant, allowing massless directions and a zero-energy ground state for the gauge theory in the fibre. The double covering structure that produces the smooth $\widetilde{Y}_{S}$ is only obtained by considering a dual description that circumvents the complications of continuous unbroken gauge symmetry, see \cite[\S2.4]{Hori:2013gga} for details.

This gauge theory description is, using the sphere partition function results of \cite{Jockers:2012dk}, sufficient for the Picard-Fuchs operator of $\widetilde{Y}_{S}$'s mirror to be obtained. This was undertaken in \cite{Hori:2013gga}, producing the Calabi-Yau differential operator $\mathcal{L}^{211}$ displayed in \eqref{eq:aesz211}.

Note that in this model, with these conventions, the smooth Calabi-Yau $\widetilde{Y}_{S}$ emerges in the phase $r\ll0$, which corresponds to the MUM point $\varphi=0$ through $\varphi=2^{-8}\text{e}^{2\pi r-\text{i}\theta}$ (with $\theta$ the theta-angle).

\subsection{A singular double-cover of an orbifold with fixed points, in the $r\gg0$ phase}
\vskip-10pt
Analysing this phase is more conveniently done after some reparametrisation. Write the $O(2)$ doublets $x_{j}$ as
\begin{equation}
x_{j}=\frac{1}{\sqrt{2}}\big(u_{j}+v_{j},-\text{i}u_{j}+\text{i}v_{j}\big)^{\text{T}},\quad j\in\{1,2,3,4\}.
\end{equation}
An element of the gauge group $O(2)\times U(1)$ can be written as a triplet $(g,h,\epsilon)$. This has $g\in U(1)$ (the original $U(1)$), $h\in U(1)\cong SO(2)\subset O(2)$, and $\epsilon\in\mathbb{Z}_{2}\cong O(2)/SO(2)$ exchanges the fields $u_{j}\leftrightarrow v_{j}$. The $U(1)$ charges of the fields $p^{a},u_{j},v_{j}$ are as follows:
\begin{equation}
\begin{array}{c|ccccccccccccc|c}
 & p^{1} & p^{2} & p^{3} & p^{4} & p^{5} & u_{1} & u_{2} & u_{3} & u_{4} & v_{1} & v_{2} & v_{3} & v_{4} & \text{F.I.}\\\hline
U(1)_{1} & 0 & 0 & 0 & 0 & 0 & 1 & 1 & 1 & 1 & -1 & -1 & -1 & -1 & 0\\
U(1)_{2} & -1 & -1 & -2 & -2 & -2 & 1 & 1 & 1 & 1 & 1 & 1 & 1 & 1 & r
\end{array}
\end{equation}

Now we will choose a different basis for $U(1)^{2}$, $\widetilde{g}=gh^{-1}$ and $\widetilde{h}=gh$. This gives us a new charge matrix 
\begin{equation}
\begin{array}{c|ccccccccccccc|c}\label{eq:P2GLSM}
 & p^{1} & p^{2} & p^{3} & p^{4} & p^{5} & u_{1} & u_{2} & u_{3} & u_{4} & v_{1} & v_{2} & v_{3} & v_{4} & \text{F.I.}\\\hline
\widetilde{U}(1)_{1} & -1 & -1 & -2 & -2 & -2 & 2 & 2 & 2 & 2 & 0 & 0 & 0 & 0 & r\\
\widetilde{U}(1)_{2} & -1 & -1 & -2 & -2 & -2 & 0 & 0 & 0 & 0 & 2 & 2 & 2 & 2 & r
\end{array}
\end{equation}
Written like this, the theory has gauge group $(U(1)^{2}\rtimes\mathbb{Z}_{2})$ where the semidirect $\mathbb{Z}_{2}$ outer automorphism exchanges the $U(1)$ factors and sends $(u_{i},v_{i},p^{1},p^{2},p^{3},p^{4},p^{5})\mapsto(v_{i},u_{i},p^{1},p^{2},p^{3},p^{4},p^{5})$. 

We use an isomorphism of groups, \begin{equation}
U(1)\times O(2) \cong U(1)^{2}\rtimes \mathbb{Z}_{2}.
\end{equation} 

We wish to make a clarifying remark, since there is also an isomorphism 
\begin{equation}
\frac{U(1)\times O(2)}{(\pm1, \pm \mathbf{1}_{2\times2})}\cong U(1)^{2}\rtimes \mathbb{Z}_{2},
\end{equation}
which in particular has been used in a similar GLSM in \cite[\S6.1]{Hori:2011pd}, and we would like to explain this subtle difference in the two models. The subtlety is that in that cited model, with gauge group $\frac{U(1)\times O(2)}{(\pm1,\pm1_{2\times2})}$, the five $p$-fields all have the same original $U(1)$ charge $-2$. After making the basis change described in our above manipulation, \text{every} chiral superfield has $U(1)$ charges divisible by 2. This would apparently give a model with nonminimal charges, but the quotienting $\mathbb{Z}_{2}\cong(\pm1,\pm\mathbf{1}_{2\times2})$ is $(\pm1,\pm1)$ in $\tilde{U}(1)_{1}\times \tilde{U}(1)_{2}$, so taking the quotient by this has the effect of dividing those problematic even $U(1)$ charges by 2. 

In the model we are considering, the original gauge group is  $U(1)\times O(2)$. After making the basis change, not all charges are divisible by 2 (note the $p^{1},p^{2}$ charges), and there is no problem presented by nonminimal charges.

The notation might look surprising, with $U(1)^{2}/\mathbb{Z}_{2}\cong U(1)^{2}$, but this is no more surprising than the isomorphism of groups $U(1)/\mathbb{Z}_{2} \cong U(1)$ where the quotient is taken by $(\pm1)$. Infinite groups can be isomorphic to quotients of themselves.

The superpotential, written in terms of $u_{j},v_{j}$, is 
\begin{equation}\label{eq:U12W}
W=2\sum_{\mu,\nu=1}^{2}p^{\mu}p^{\nu}S_{\mu\nu}^{ij}u_{i}v_{j}+2\sum_{\alpha=3}^{5}p^{\alpha}S_{\alpha}^{ij}u_{i}v_{j}.
\end{equation}
With $r\gg0$ the F/D terms force all $p$-fields to vanish, and impose $\sum_{i}|u_{i}|^{2}=\sum_{i}|v_{i}|^{2}\neq0$. Modding out by the gauge symmetry means the $u,v$ furnish a $\left(\mathbb{P}^{3}\times\mathbb{P}^{3}\right)/\langle\tau\rangle$, with $\tau$ exchanging the $\mathbb{P}^{3}$. The F-terms $\partial_{p^{3}}W=\partial_{p^{4}}W=\partial_{p^{5}}W=0$ carve out three bilinears. There remains an unbroken $\mathbb{Z}_{2}$, generated by the element $(-1,-1)\in U(1)^{2}$ that acts trivially on $(u_{i},v_{i})$.

So in this phase ($r\gg0$) (again, see \cite{Hori:2013gga} for more details on the phase analysis up to this stage), the theory flows to a fibration of $\mathbb{Z}_{2}$ Landau-Ginzburg orbifolds for two chiral superfields $(p^{1},p^{2})$, fibred over a quotient space that was denoted $M_{S'}/\langle\tau\rangle$ in \cite{Hori:2013gga}, which we will denote by $B$. The covering space, denoted $M_{S'}$ in \cite{Hori:2013gga} and $Y$ by us, is a smooth Fano threefold given by the vanishing locus of three bilinears in $\mathbb{P}^{3}\times\mathbb{P}^{3}$:
\begin{equation}
Y=\cicy{\mathbb{P}^{3}\\\mathbb{P}^{3}}{1&1&1\\1&1&1}.
\end{equation}
The $\mathbb{Z}_{2}$ symmetry $\tau:Y\rightarrow Y$ is induced by exchanging the two ambient $\mathbb{P}^{3}$. The quotient space $B=Y/\langle\tau\rangle$ has 8 singularities, the fixed points of the $\mathbb{Z}_{2}$ action $\tau$.

Bear in mind that the group $\langle\tau\rangle\cong\mathbb{Z}_{2}$ and the $\mathbb{Z}_{2}$ gauge symmetry of the LG theory in the fibre are distinct. Hori and Knapp leave it as an open problem to determine whether the $\mathbb{Z}_{2}$ orbifold in the fibre produces a double-cover structure or not. Such a double cover structure could be provided by decomposition \cite{Hellerman:2006zs,Sharpe:2013anr}.

We produce evidence that the double cover is realised, validating our naive guess that decomposition does give a double cover here, by using topological string theory up to genus 2 as a probe of this phase. Fitting with results from \cite{Katz:2022lyl} indicates that there is indeed a singular double cover (see our discussion around \eqref{eq:system}). So we infer that the theory flows to probe a double cover of $B$ that is ramified on the determinantal locus of the LG fibre theory's mass matrix $S_{\mu\nu}(u,v)=S_{\mu\nu}^{ij}u_{i}v_{j}$, which depends on the homogeneous coordinates $[u_{1}:u_{2}:u_{3}:u_{4}]$, $[v_{1}:v_{2},v_{3},v_{4}]$ of $\mathbb{P}^{3}\times\mathbb{P}^{3}$. We find that the symmetric determinant locus $\left\{(u,v)\in Y\;\;|\;\;\text{Det}\left[S_{\mu\nu}(u,v)\right]=0\right\}$ is a singular surface with 20 nodes. Quotienting by the $\tau$ action leaves 10 nodes, and we write
\begin{equation}
D=\left\{(u,v)\in B\;\;|\;\;\text{Det}\left[S_{\mu\nu}(u,v)\right]=0\right\}
\end{equation}

We will write $X$, to denote the singular threefold given by double covering $B$ with branch locus $D$.

Naively, in addition to those 10 nodes $X$ would also have 16 fixed-point singularities, the double cover doubling the 8 fixed point singularities of $B$. This is wrong. In fact, double covering $B$ over a smooth degree-(2,2) hypersurface will produce a smooth Calabi-Yau threefold without any orbifold singularities. We argue for this by appealing to results of Lee \cite{Lee:2019ab} on smooth double covers of Fano threefolds with quotient singularities.

Such singular double covers, whose nodes arise from nodes of the branching locus, have been investigated from the perspective of topological string theory in \cite{Katz:2022lyl,Katz:2023zan}. The $r\gg0$ phase under current investigation can be treated along similar lines to these references, whose results we make use of. Deforming away the nodes on the ramification locus gives a smooth Calabi-Yau threefold $X_{\text{def}}$. When the nodes are such that there does not exist a crepant K{\"a}hler resolution of $X$, then exceptional curves in a non-K{\"a}hler resolution $\widehat{X}$ are torsion and support the fractional B-fields detailed in \cite{Katz:2022lyl}. This provides a new class of string backgrounds closely related to the discrete torsion models \cite{Vafa:1994rv}. The B-fields stabilise the singularities, obstructing the smoothing deformations but rendering the worldsheet theory, for the nonlinear sigma model probing $X$, regular.

\subsection{The smooth threefold $X_{\text{def}}$}\label{sect:DCgeometry}
\vskip-10pt
We find ourselves faced with needing to account for the fixed-point singularities of $B$. Here we will make some geometrical discussion of smooth double covers of singular spaces. We are primarily focussed on our example at hand, from the Hori--Knapp model, but many of these details should prove useful for studying further threefolds. 

Let $B$ be a $\mQ$--Fano threefold of Fano index 1 having only cyclic quotient singularities. Let $q: Y\to B$ be a (canonical) smooth double cover. There is a classification of such threefolds by Sano~\cite{Sano:1995ab} which yields 16 cases. We are interested in case No. 9. Note again that compared to \cite{Hori:2013gga} we have relabelled $Y\cong M_{S'}$ and $B\cong M_{S'}/\langle\tau\rangle$.

In this case $Y$ is a complete intersection of three divisors of degree $(1,1)$ in $\mP^3 \times \mP^3$ invariant under the involution $\tau': \mP^3 \times \mP^3 \to \mP^3 \times \mP^3,  (u,v) \mapsto (v:u)$:
\[
  Y = \{ (u,v) \in \mP^3\times \mP^3 \mid f_1(u,v) \equiv S_{3}^{ij}u_{i}v_{j} = 0,\; f_2(u,v) \equiv S_{4}^{ij}u_{i}v_{j}= 0,\; f_3(u,v) \equiv S_{5}^{ij}u_{i}v_{j} = 0  \} 
\]
where the complex numbers $S_{\alpha}^{ij}$ are those appearing in the superpotential \eqref{eq:U12W}.

Let $H_1, H_2$ denote the hyperplane classes of the two $\mP^3$ factors, respectively. Then $-K_Y = H_1+H_2|_Y$, hence the anticanonical degree of $Y$ is $(-K_Y)^3 = 20$. Also, by the homotopy Lefschetz theorem $\pi_1(Y) \cong \pi_1(\mP^3\times \mP^3) = 1$. We will also need its Euler number which is easily computed from the normal bundle sequence
\[
  c(T_Y) = \frac{(1+H_1)^4(1+H_2)^4}{(1+H_1+H_2)^3}
\]
Its degree 3 term vanishes so $\chi(Y) = 0$. Finally, by Kodaira vanishing of the ample divisor $-K_Y$ we have $h^i(Y,\cO_Y)  = 0$ for all $i>0$. Since $Y$ is a complete intersection, we can use the Koszul complex for $\cO_Y$ to compute $h^0(Y,\cO_Y)=1$. Since $Y$ is proper, it is connected. 

The restriction of the involution $\tau'$ to $Y$, denoted by $\tau$, fixes eight points. The corresponding singularities on $B = Y /\langle \tau \rangle$ are terminal quotient singularities of type $\frac{1}{2}(1,1,1)$.

By adjunction $-K_Y = \cO_{Y}(1,1)$ as line bundles, but at a point $y\in Y$, the involution $\tau$ acts by $-1$ on $\det T_yY$ and by $+1$ on $\cO_{Y,y}(1,1)$. So $\cO_{Y}(1,1)$ descends to a line bundle on $B$ which we denote by $L$. On the other hand, $K_Y = q^*K_B$. As equivariant line bundles, the squares of $K_Y$ and $ \cO_{Y}(1,1)$ agree. Hence, on the quotient $B$, $-2K_B \sim 2L$ but $-K_B \not \sim L$ since $K_B+L$ is not a Cartier divisor at the singular locus. The projection formula for the map $q$ yields
\[
  L^3 = \frac{1}{2} \int_Y (H_1+H_2)^3 = 10.
\]
Moreover, the line bundle $L$ is globally generated, so is $2L$. We take
\[
  D_{\text{def}} = \{ (u,v) \in B \mid S(u,v) = 0 \}
\]
where $S(u,v)$ is a general polynomial, which is quadratic in each of $u$ and $v$, and obeys $S(u,v)=S(v,u)$. By Bertini, such a general member $D_{\text{def}} \in |2L|$ is smooth over the regular locus of $B$, and also misses the singular locus, so is smooth everywhere. The invariant subsheaf of $q_*\cO_Y$ is $\cO_B$. By averaging local functions, $H^i(B,\cO_B)$ is a direct summand of $H^i(Y,\cO_Y)$, hence $h^i(B,\cO_B)= 0$ for all $i>0$. 

To obtain a smooth double cover Calabi--Yau threefold $X_{\text{def}}$ we can therefore apply~\cite[Theorem 2.2]{Lee:2019ab}: Let $B$ be a projective three-dimensional variety with singularities of type $\frac{1}{2}(1, 1, 1)$ such that $h^1(B, \cO_B ) = h^2(B, \cO_B ) = 0$. Suppose  that the linear system $| - 2K_B|$ contains a smooth surface $D_{\text{def}}$, then there is Calabi–Yau threefold $X$ that is a double covering of $B$ with the branch locus $D_{\text{def}} \cup \text{Sing}(B)$. This explains why the 8 quotient singularities on $B\cong M_{S'}/\langle\tau\rangle$ arising from GLSM analysis in the Hori--Knapp model do not persist in the double cover (after we deform the branching locus from $D$ to $D_{\text{def}}$).

Next, we determine the topological invariants of $X_{\text{def}}$. To do so, consider the following diagram in the proof of~\cite[Prop. 2.4]{Lee:2019ab}
\[
  \begin{tikzcd}
    & Z \ar[dr, "s"] \ar[dl, "r" '] & \\
    X_{\text{def}} \ar[dr, "p" '] & & Y \ar[dl, "q"] \\
    & B &
  \end{tikzcd}
\]
where $Z$ is the normalized fiber product of $X_{\text{def}}$ and $Y$. The map $r: Z\to X_{\text{def}}$ is an \'etale double cover, while the map $s: Z \to Y$ is the branched double cover of $Y$ with branching divisor $Q=q^{-1}D_{\text{def}} \in |-2K_Y|$. The variety $Z$ can be realized as the smooth complete intersection
\[
  Z = \{ (u,v,y) \in P \mid f_1 = f_2 = f_3 = 0, y^2 = S(u,v) \}
\]
in the toric variety $P$ given by the weight matrix
\[
  \begin{pmatrix}
    1 & 1 & 1 & 1 & 0 & 0 & 0 & 0 & 1\\
    0 & 0 & 0 & 0 & 1 & 1 & 1 & 1 & 1
  \end{pmatrix}  
\]
where $u_i$ have weight $(1,0)$, $v_j$ have weight $(0,1)$, and $y$ has weight $(1,1)$. This complete intersection is deformation equivalent to the complete intersection $Z'$ in $\mP^3
\times \mP^3$ given by two hypersurfaces of degree $(1,1)$ and one of degree $(2,2)$. To see this, deform $f_3=0$ to $f_3 = ty$. At $t\not=0$, $y$ can be eliminated to give $f_3^2-t^2 S = 0$. Again, by the homotopy Lefschetz theorem $\pi_1(Z) \cong \pi_1(\mP^3\times \mP^3) = 1$.

This reasoning has a nice consequence outside the scope of this paper. It provides a new example of a one-parameter Calabi-Yau threefold $X_{\text{def}}$ that is `almost' a CICY quotient. The CICY $Z'$ does not appear in the existing tables of smooth CICY quotients \cite{Braun:2010vc,Constantin:2016xlj} (the CICY number to look for is 7863, as in \cite{LukasWebsite}). Indeed, exchanging the two ambient $\mathbb{P}^{3}$ factors leads to 16 fixed points, with the action not being free on $Z'$. This problem gets circumvented by deformation to the complete intersection variety $Z$ in the toric variety $P$. We will go on to study the mirror Picard--Fuchs operator for $X_{\text{def}}$, and find an interesting connection to the Picard--Fuchs operator for the mirror of $Z'$ (on the symmetric locus in $Z'$'s two-parameter moduli space)

$X_{\text{def}}$ is connected since the fiber of $p$ over a point $x\in X_{\text{def}}$ of the branch locus consists of a single point (with multiplicity two). If $X_{\text{def}}$ were disconnected, then there would have to be a point in each connected component over $x$.

The branch surface $Q$ in $Y$ is smooth and ample. Let $R$ be the reduced ramification divisor of $r$. The restriction $r|_R : R \to Q$ is an isomorphism. Since $2R= r^*Q$ and $r$ is finite, $R$ is ample on $Z$. Thus both $R \subset Z$ and $Q \subset Y$ are smooth ample divisors in smooth projective threefolds. By the homotopy Lefschetz formula,
\[
  \pi_1(Z) \cong \pi_1(R) \cong \pi_1(Q) \cong \pi_1(Y) = 1.
\]
Since both $Z$ and $X_{\text{def}}$ are connected, we have $\pi_1(X_{\text{def}}) \cong \operatorname{Deck}(Z/X_{\text{def}}) \cong \mZ/2\mZ$.

For the numerical invariants we set $H = p^*L$. Then, by the projection formula for $p$,
\[
   H^3 = 2 L^3 = 20. 
\]
Since $20$ is not a cube, we see that $H$ is primitive modulo torsion. From~\cite[Prop. 2.4]{Lee:2019ab} we get
\[
  \begin{aligned}
    c_2(X_{\text{def}}) H &= (-K_Y)^3 + 24 = 44\\
    \chi(X_{\text{def}}) &= \chi(Y) - 24 - 2 (-K_Y)^3 = -64
  \end{aligned}
\]
From the Euler number we get $h^{2,1}(X_{\text{def}}) = 33$.

Finally, we consider determinantal surfaces $\hat{D}$ given by $S(x,y) = ad-bc$ for general independent sections $a,b,c,d$ of $L$. Then $\hat{D}$ is singular only when each of the four sections vanishes which is of codimension 4. Hence, $\hat{D}$ and the double cover are smooth. If, however, $b=c$, then the singular locus is of codimension 3 and consists of $L^3 = 10$ transverse points. At each such point, $(a,b,c)$ are local coordinates and the local equation of the cover is $w^2 = ad - b^2$, which is an ordinary threefold node. For general such $D$, as was obtained in the GLSM analysis where $D$ was given by the locus of $\text{Det}\left[S_{\mu\nu}(u,v)\right]=0$ in $B\cong M_{S'}/\langle\tau\rangle$ where $S_{\mu\nu}=S_{\nu\mu}$, the 8 quotient singularities are missed, hence the singular Calabi--Yau threefold $X$ has 10 nodes lying over the smooth locus of $B$. This discussion also shows that $X$ has a smooth deformation $X_{\text{def}}$ by deforming away from $b=c$. 

A similar construction applies to five other Fano-Enriques threefolds, four of which are discussed in \cite{Lee:2019ab} and the last one is obtained from No. 6 in \cite{Sano:1995ab}.

\subsection{The Picard-Fuchs system for $X_{\text{def}}$ from two GLSMs}
\vskip-10pt
In order to obtain periods and a mirror Picard-Fuchs equation $X_{\text{def}}$, we will realise $X_{\text{def}}$ in a GLSM construction and then apply the sphere partition function technology for obtaining PF systems from GLSM data \cite{Jockers:2012dk}.

In fact, we can provide two GLSMs for the $h^{11}=1$ Calabi-Yau threefold $X_{\text{def}}$.

Both of these computations will return AESZ18 as the mirror Picard-Fuchs operator.
\begin{equation}
\mathcal{L}^{18}=\theta^{4}-4z(1+2\theta)^{2}\left(1+3\theta+3\theta^{2}\right)-16z^{2}(1+2\theta)(3+2\theta)(3+4\theta)(5+4\theta).
\end{equation} 

This Calabi-Yau operator is already known \cite[\S8.3]{batyrev1995generalized} to arise by taking the two-parameter family of CICYs
\begin{equation}\label{eq:CICY7863}
Z'\cong\cicy{\mathbb{P}^{3}\\\mathbb{P}^{3}}{1&1&2\\1&1&2}^{h^{11}=2}_{\chi=-128},
\end{equation}
forming the mirror period $\varpi_{0}(z_{1},z_{2})=\sum_{n_{1},n_{2}}\frac{(n_{1}+n_{2})!^{2}(2n_{1}+2n_{2})!}{n_{1}!^{4}n_{2}!^{4}}z_{1}^{n_{1}}z_{2}^{n_{2}}$, and setting $z_{1}=z_{2}=z$. This gives a period function
\begin{equation}
\varpi_{0}^{18}(z)=1+4z+108z^{2}+3280z^{3}+...
\end{equation}
that is annihilated by AESZ18.

In fact, one can also obtain AESZ18 from the GLSM for $Z'$ after equating its two F.I. parameters $r_{1}$, $r_{2}$. This will make manipulating the sphere partition functions in the following subsections much simpler, so here we give the $U(1)^{2}$ GLSM for $Z'$. The charge matrix is
\begin{equation}\label{eq:Zpglsm}
\begin{array}{c|ccccccccccc|c}
  & u_{1} & u_{2} & u_{3} & u_{4} & v_{1} & v_{2} & v_{3} & v_{4} & p^{1} & p^{2} & q\\\hline
U(1) & 1 & 1 & 1 & 1 & 0 & 0 & 0 & 0 & -1 & -1 & -2 & r_{1}\\
U(1) & 0 & 0 & 0 & 0 & 1 & 1 & 1 & 1 & -1 & -1 & -2 & r_{2}\\
U(1)_{V} & 2\mathfrak{q} & 2\mathfrak{q} & 2\mathfrak{q} & 2\mathfrak{q} & 2\mathfrak{q} & 2\mathfrak{q} & 2\mathfrak{q} & 2\mathfrak{q} & 2-4\mathfrak{q} & 2-4\mathfrak{q} & 2-8\mathfrak{q} & 
\end{array}.
\end{equation}
The superpotential is 
\begin{equation}
W=p^{1}L_{1}(u,v)+p^{2}L_{2}(u,v)+q S(u,v),
\end{equation}
with $L_{1}$, $L_{2}$ two generic bilinears and $S(u,v)$ a generic symmetric biquadratic. In the phase $r_{1},r_{2}\gg0$ this model realises $Z'$ as a complete intersection in a toric variety $\mathbb{P}^{3}\times\mathbb{P}^{3}$.

Now we can apply the localisation computation of mirror periods for $X_{\text{def}}$ as described in \cite{Jockers:2012dk}, which applies the supersymmetric localisation results of \cite{Benini:2012ui,Doroud:2012xw}. Using \cite[(eq. 3.1)]{Jockers:2012dk} with the GLSM data in \eqref{eq:Zpglsm}, the sphere partition function $Z_{S^{2}}(Z')$ is found to be the following function of the F.I. parameter $r$ and theta-angle $\theta$:
\begin{equation}\label{eq:ZpZS2}
Z_{S^{2}}(Z')=\frac{1}{2}\sum_{m_{1},m_{2}\in\mathbb{Z}}\int\frac{\text{d}\sigma_{1}}{2\pi}\frac{\text{d}\sigma_{2}}{2\pi}\text{e}^{-4\pi\text{i}r_{1}\sigma_{1}-\text{i}\theta_{1} m_{1}}\text{e}^{-4\pi\text{i}r_{2}\sigma_{2}-\text{i}\theta_{2} m_{2}}\,Z_{u}^{4}\,Z_{v}^{4}\,Z_{p}^{2}\,Z_{q},
\end{equation}
where we write
\begin{equation}\label{eq:Zs}
\begin{aligned}
Z_{u}&=\frac{\Gamma(\mathfrak{q}-\text{i}\sigma_{1}-\frac{1}{2}m_{1})}{\Gamma(1-\mathfrak{q}+\text{i}\sigma_{1}-\frac{1}{2}m_{1})},\\[5pt]
Z_{v}&=\frac{\Gamma(\mathfrak{q}-\text{i}\sigma_{2}-\frac{1}{2}m_{2})}{\Gamma(1-\mathfrak{q}+\text{i}\sigma_{2}-\frac{1}{2}m_{2})},\\[5pt]
Z_{p}&=\frac{\Gamma(1-2\mathfrak{q}+\text{i}\sigma_{1}+\text{i}\sigma_{2}+\frac{m_{1}+m_{2}}{2})}{\Gamma(2\mathfrak{q}-\text{i}\sigma_{1}-\text{i}\sigma_{2}+\frac{m_{1}+m_{2}}{2})},\\[5pt]
Z_{q}&=\frac{\Gamma(1-4\mathfrak{q}+2\text{i}\sigma_{1}+2\text{i}\sigma_{2}+2\frac{m_{1}+m_{2}}{2})}{\Gamma(4\mathfrak{q}-2\text{i}\sigma_{1}-2\text{i}\sigma_{2}+2\frac{m_{1}+m_{2}}{2})}.
\end{aligned}
\end{equation}
Following the procedure described in \cite[\S3.3]{Jockers:2012dk}), the above integral expression produces $\varpi_{0}(z_{1},z_{2})$ as the holomorphic factor of the coefficient of $\zeta(3)$ after taking residues. This identifies $z_{j}=\text{e}^{-2\pi r_{j}+\text{i}\theta_{j}}$.

A one-parameter GLSM for the orbifold $Z'/\mathbb{Z}_{2}$ can also be considered. We defer discussion of this, and also the different related integral structures for AESZ18 related to $X_{\text{def}}$ and $Z'$, to \sref{App:Orbifold}.

\subsubsection{A perturbative realisation of $X_{\text{def}}$}
\vskip-5pt
Our first GLSM for $X_{\text{def}}$ has gauge group $U(1)^{2}\rtimes\mathbb{Z}_{2}$, with the outer automorphism $\mathbb{Z}_{2}$ that defines the semidirect product acting by exchange of the $U(1)$ factors. The charge matrix is
\begin{equation}\label{eq:XdefpertGLSM}
\begin{array}{c|ccccccccccccc|c}
&y & u_{1} & u_{2} & u_{3} & u_{4} & v_{1} & v_{2} & v_{3} & v_{4} & p^{1} & p^{2} & p^{3} & q & \text{F.I.}\\\hline
U(1)     & 1 & 1 & 1 & 1 & 1 & 0 & 0 & 0 & 0 & -1 & -1 & -1 & -2 & r\\
U(1)     & 1 & 0 & 0 & 0 & 0 & 1 & 1 & 1 & 1 & -1 & -1 & -1 & -2 & r\\
U(1)_{V} & 4\mathfrak{q}  & 2\mathfrak{q}  & 2\mathfrak{q}   & 2\mathfrak{q}   & 2\mathfrak{q}  & 2\mathfrak{q}  & 2\mathfrak{q}  & 2\mathfrak{q}  & 2\mathfrak{q} &  2-4\mathfrak{q}   & 2-4\mathfrak{q}   & 2-4\mathfrak{q}   &  2-8\mathfrak{q}  &  
\end{array}
\end{equation}
The $\mathbb{Z}_{2}$ factor of the gauge group acts trivially on $y,p^{a},q$ and exchanges $u_{i}\leftrightarrow v_{i}$.

The superpotential is chosen nongenerically,
\begin{equation}
W=p^{a}L_{a}(u,v)+q\left(y^{2}-S(u,v)\right),
\end{equation}
with $L_{a}$ three generic bilinears and $S(u,v)$ a generic symmetric biquadric.

At large volume $r\gg0$, the $u,v,y$ fields get a VEV. The $p^{a},q$ fields are set to zero (a consequence of the D-terms plus separate genericity assumptions for $L_{a}$ and $S$), and their associated F-term equations $\partial_{p^{a}}W=\partial_{q}W=0$ give the variety
\begin{equation}\label{eq:toric}
\begin{aligned}
L_{a}(u,v)&=0\\
y^{2}=S(u,v)
\end{aligned}
\end{equation}
in the toric variety defined by the scaling laws
\begin{equation}
\begin{array}{c|ccccccccc}
                  & y & u_{1} & u_{2} & u_{3} & u_{4} & v_{1} & v_{2} & v_{3} & v_{4} \\\hline
\mathbb{C}^{*}_{1}& 1 & 1 & 1 & 1 & 1 & 0 & 0 & 0 & 0\\
\mathbb{C}^{*}_{2}& 1 & 0 & 0 & 0 & 0 & 1 & 1 & 1 & 1
\end{array}
\end{equation}
After modding out by the gauge symmetry $u_{i}\leftrightarrow v_{i}$, we see that the three bilinear equations $L_{a}=0$ cut out $B$. The extra coordinate $y$, obeying $y^{2}=S(u,v)$, provides a double cover branched over $S(u,v)=0\subset B$.

Now we again apply \cite[(eq. 3.1)]{Jockers:2012dk} with the GLSM data in \eqref{eq:XdefpertGLSM}. This produces
\begin{equation}
Z_{S^{2}}(X_{\text{def}})=\frac{1}{2}\sum_{m_{1},m_{2}\in\mathbb{Z}}\int\frac{\text{d}\sigma_{1}}{2\pi}\frac{\text{d}\sigma_{2}}{2\pi}\text{e}^{-4\pi\text{i}r\sigma_{1}-\text{i}\theta m_{1}}\text{e}^{-4\pi\text{i}r\sigma_{2}-\text{i}\theta m_{2}}\,Z_{u}^{4}\,Z_{v}^{4}\,Z_{y}\,Z_{p}^{3}\,Z_{q},
\end{equation}
where $Z_{u}$, $Z_{v}$, $Z_{p}$, $Z_{q}$ are as in \eqref{eq:Zs} and
\begin{equation}
\begin{aligned}
Z_{y}&=\frac{\Gamma(2\mathfrak{q}-\text{i}\sigma_{1}-\text{i}\sigma_{2}-\frac{m_{1}+m_{2}}{2})}{\Gamma(1-2\mathfrak{q}+\text{i}\sigma_{1}+\text{i}\sigma_{2}-\frac{m_{1}+m_{2}}{2})},\\[5pt]
\end{aligned}
\end{equation}
Now, recall the Gamma function identity $\Gamma(x)\Gamma(1-x)=\frac{\pi}{\sin(\pi x)}$. This provides a cancellation:
\begin{equation}
Z_{p}Z_{y}=(-1)^{m_{1}+m_{2}}.
\end{equation}
This means that $Z_{S^{2}}$ simplifies, in the integrand we can replace $Z_{u}^{4}Z_{v}^{4}Z_{y}Z_{p}^{3}Z_{q}$ with $(-1)^{m_{1}+m_{2}}Z_{u}^{4}Z_{v}^{4}Z_{p}^{2}Z_{q}$. Up to the sign $(-1)^{m_{1}+m_{2}}$ that is removed by changing the sign of the algebraic coordinate $z=\text{e}^{-2\pi r+\ii\theta}$, the resulting $Z_{S^{2}}(X_{\text{def}})$ is identical to the result \eqref{eq:ZpZS2} for the GLSM \eqref{eq:Zpglsm} describing the CICY $Z'$, after setting $r_{1}=r_{2}=r$.

In conclusion, the mirror period $\varpi_{0}(\varphi)$ read off from $Z_{S^{2}}(X_{\text{def}})$ is annihilated by AESZ18.

\subsubsection{A nonperturbative realisation of $X_{\text{def}}$}
\vskip-5pt
We can also use a decomposition approach to constructing the smooth double cover of $B$. To do this we use a gauge group $\left(U(1)^{2}\rtimes\mathbb{Z}_{2}\right)\times\mathbb{Z}_{2}$. The $\mathbb{Z}_{2}$ in the semidirect product again exchanges the two $U(1)$ factors. The charge assignments are
\begin{equation}\label{eq:XdefnonpertGLSM}
\begin{array}{c|cccccccccccc|c}
    & u_{1} & u_{2} & u_{3} & u_{4} & v_{1} & v_{2} & v_{3} & v_{4} & p^{1} & p^{2} & p^{3} & s & \text{F.I.}\\\hline
U(1) &  1&      1&      1&      1&      0&      0&      0&      0&     -1&     -1&     -1& -1& r\\
U(1) &  0&      0&      0&      0&      1&      1&      1&      1&     -1&     -1&     -1& -1& r\\
\mathbb{Z}_{2} & + & + & + & + & + & + & + & + & + & + & + & -1 & \\
U(1)_{V} & 2\mathfrak{q} & 2\mathfrak{q} & 2\mathfrak{q} & 2\mathfrak{q} & 2\mathfrak{q} & 2\mathfrak{q} & 2\mathfrak{q} & 2\mathfrak{q} & 2-4\mathfrak{q} & 2-4\mathfrak{q} & 2-4\mathfrak{q} & 1-4\mathfrak{q} &
\end{array}
\end{equation}
The `semidirect' $\mathbb{Z}_{2}$ acts trivially on $p^{a},s$ and exchanges $u_{i}\leftrightarrow v_{i}$. The additional discrete $\mathbb{Z}_{2}$ acts by the signs indicated in the above charge matrix. The superpotential is
\begin{equation}
W=p^{a}L_{a}(u,v)+s^{2}S(u,v).
\end{equation}
At large volume $r\gg0$ the $p^{a},s$ fields get set to 0 and the $u,v$ modulo gauge symmetries furnish $\mathbb{P}^{3}\times\mathbb{P}^{3}/\mathbb{Z}_{2}$. The F-terms $\partial_{p^{a}}W=0$ carve out three bilinears $L_{a}(u,v)=0$ in $\mathbb{P}^{3}\times\mathbb{P}^{3}/\mathbb{Z}_{2}$, again giving $B$. This results in a hybrid theory for the fluctuations of $s$, over the base $B$, with hybrid superpotential $W_{\text{eff}}=S(\langle u\rangle,\langle v\rangle)s^{2}$. Over a generic point the $s$ field is massive, but it becomes massless on $S(u,v)=0$. This is the setup for decomposition \cite{Hellerman:2006zs,Sharpe:2013anr} whereby in this case the IR theory is a nonlinear sigma model probing the smooth Calabi-Yau given by double covering $B$ with ramification at the smooth hypersurface $S(u,v)=0$, which by Lee's theorem \cite{Lee:2019ab} unfolds the orbifold singularities.

Now we can again compute $Z_{S^{2}}$, this time using the GLSM data \eqref{eq:XdefnonpertGLSM}. This provides
\begin{equation}
Z_{S^{2}}(X_{\text{def}})=\frac{1}{2}\sum_{m_{1},m_{2}\in\mathbb{Z}}\int\frac{\text{d}\sigma_{1}}{2\pi}\frac{\text{d}\sigma_{2}}{2\pi}\text{e}^{-4\pi\text{i}r\sigma_{1}-\text{i}\theta m_{1}}\text{e}^{-4\pi\text{i}r\sigma_{2}-\text{i}\theta m_{2}}\,Z_{u}^{4}\,Z_{v}^{4}\,Z_{p}^{3}\,Z_{s},
\end{equation}
where the $Z_{u},Z_{v},Z_{p}$ are as in \eqref{eq:Zs} but
\begin{equation}
Z_{s}=\frac{\Gamma(\frac{1}{2}-2\mathfrak{q}+\text{i}\sigma_{1}+\text{i}\sigma_{2}+\frac{m_{1}+m_{2}}{2})}{\Gamma(\frac{1}{2}+2\mathfrak{q}-\text{i}\sigma_{1}-\text{i}\sigma_{2}+\frac{m_{1}+m_{2}}{2})}.
\end{equation}
Now recall the Gamma function duplication identity, $\Gamma(x)\Gamma(\frac{1}{2}+x)=\sqrt{\pi}2^{1-2x}\Gamma(2x)$. This allows us to see that
\begin{equation}
Z_{s}Z_{p}=\frac{1}{2}2^{8\mathfrak{q}}2^{4\text{i}(\sigma_{1}+\sigma_{2})}Z_{q},
\end{equation}
allowing us once again (after scaling the algebraic coordinate by $z\mapsto2^{4}z$) to simplify our integrand to contain $Z_{u}^{4}Z_{v}^{4}Z_{p}^{2}Z_{q}$. Again, one recognises $Z_{S^{2}}(Z')$ from \eqref{eq:ZpZS2}, with the F.I. parameters equated. 

So, again, the mirror Picard-Fuchs system is AESZ18.

\section{Considerations from topological string theory}
\subsection{The holomorphic ambiguity and its determination}\label{sect:fixing}
\vskip-10pt
In order to obtain the MSW result \eqref{eq:h1intro}, and make any checks on it, we need GV invariants of $\widetilde{Y}_{S}$. These are encoded in topological string free energies $\mathcal{F}_{g}$ (B-model) and $F_{g}$ (A-model), which are computed using the solution approach to topological string theory developed across \cite{Bershadsky:1993cx,Bershadsky:1993ta,Yamaguchi:2004bt,Huang:2006hq,Alim:2007qj,Hosono:2007vf,Haghighat:2008ut}. 

This operator $\mathcal{L}^{211}$ annihilates a fundamental period
\begin{equation}
\varpi_{0}(\varphi)=1+208\varphi+531216\varphi^{2}+216830080\varphi^{3}+10900554288400\varphi^{4}+...\,.
\end{equation}

The operator AESZ211 has a second MUM point at $\varphi=\infty$. After a change of variables $\phi=\frac{1}{2^{12}\varphi^{2}}$, the periods annihilated by $\mathcal{L}^{211}$ can be obtained in expansions about $\phi=0$. The holomorphic period is
\begin{equation}
\varpi_{0}^{H}(\phi)=\phi+28\phi^{3}+4716\phi^{5}+1226800\phi^{7}+389349100\phi^{9}+...\,.
\end{equation}

We will take the mirror symmetry computation of Gopakumar-Vafa invariants $n^{(g)}_{\beta}$ from the Picard-Fuchs system to be understood in this paper, see \cite[Appendix A]{Knapp:2025hnf} for a review of this computation in notation aligned with this paper. 

This process requires solving the holomorphic anomaly equations \cite{Bershadsky:1993cx,Bershadsky:1993ta} for $\mathcal{F}_{g}(\varphi)$ (in its holomorphic limit) up to rational functions $f^{(g)}(\varphi)$, the holomorphic ambiguities. Then the A-model $F_{g}(t)$ is obtained from 
\begin{equation}
F_{g}(t)=\varpi_{0}(\varphi)^{2g-2}\mathcal{F}_{g}(\varphi)\bigg|_{\varphi=\varphi(t)},\qquad t=\frac{1}{2\pi\text{i}}\frac{\varpi_{1}(\varphi)}{\varpi_{0}(\varphi)},
\end{equation}
where $\varpi_{1}(\varphi)=\varpi_{0}(\varphi)\log(\varphi)+O(\varphi)$ is the single-log Frobenius period annihilated by $\mathcal{L}^{211}$.

The holomorphic ambiguity can be put in the form
\begin{equation}\label{eq:amb}
f^{(g)}(\varphi)=\sum_{k=0}^{g-1}b_{k}\varphi^{k}+\sum_{k=0}^{3g-3}\frac{b^{\text{App}}_{k}}{(1-1280\varphi)^{k}}+\sum_{k=0}^{2g-2}\frac{b^{\text{Con}}_{k,0}+b^{\text{Con}}_{k,1}\varphi}{\left(1-8704\varphi+65536\varphi^{2}\right)^{k}},
\end{equation}
and the $b$ must be determined before any GV invariants can be read off from $F_{g}$. These $b$ can be constrained by the following assumptions (C1-C4):

(C1): The known degree-0 genus-g Gromov-Witten invariants \cite{Marino:1998pg,Gopakumar:1998ii,Faber:1998gsw}, i.e. the constant term in the expansion
\begin{equation}
F_{g}(t)=\frac{(-1)^{g-1}B_{2g}B_{2g-2}}{2g(2g-2)(2g-2)!}+\sum_{\beta>0}\left(n^{(g)}_{\beta}+B^{(g)}\left(n^{(h<g)}_{\beta}\right)\right)\text{Li}_{3-2g}\left(\text{e}^{2\pi\text{i}\beta\,t}\right),
\end{equation}
fixes $b_{0}$. Here the bubbling contributions from lower genera $B^{(g)}$ are fixed by the Gopakumar-Vafa formula 
\begin{equation}\label{eq:GV}
F^{\text{All genus}}(t,\lambda)=\sum_{g=0}^{\infty}\lambda^{2g-2}F_{g}(t)=\sum_{g=0}^{\infty}\sum_{\beta}\sum_{m=1}^{\infty}\frac{n^{(g)}_{\beta}}{m}\left(2\sin\left(\frac{m\lambda}{2}\right)\right)^{2g-2}\text{e}^{2\pi\text{i}m\beta\,t}.
\end{equation}

(C2): Castelnuovo vanishing for the GV invariants of $\widetilde{Y}_{S}$. The numbers $n^{(g)}_{\beta}$ in \eqref{eq:GV} must vanish unless $g\leq g_{\text{Castelnuovo}}(\beta)$, with
\begin{equation}\label{eq:Castelnuovo}
g_{\text{Castelnuovo}}(\beta)=\begin{cases}
\lfloor \frac{\beta}{3}+\frac{2\beta^{2}}{3\kappa_{111}} \rfloor +1& \beta<\kappa_{111},\\
\lfloor \frac{\beta}{2}+\frac{\beta^{2}}{2\kappa_{111}} \rfloor+1 & \beta\geq\kappa_{111}.
\end{cases}
\end{equation}
This was employed to great effect for the quintic and other hypergeometric models in \cite{Huang:2006hq}, which only employed the lower line's bound above. The stronger upper line was obtained in \cite{Alexandrov:2023zjb}. 

(C3): The conifold gap condition \cite{Huang:2006hq}. When expanding the free energies about the conifold points where $1-8704\varphi+65536\varphi^{2}=0$, in a suitably normalised coordinate $t_{c}$ (which we fix using \cite[\S8.7]{Elmi:2020jpy}), we require
\begin{equation}\label{eq:congap}
F_{g}(t_{c})=|G_{c}|\frac{(-1)^{g-1}B_{2g}}{2g(2g-2)t_{c}^{2g-2}}\;+\;\text{terms regular in }t_{c}.
\end{equation}
The fixes all $b^{\text{Con}}_{k,0},\,b^{\text{Con}}_{k,1}$. The irreducibility of our discriminant locus over $\mathbb{Q}$ presents some computational challenges dealt with by the approach of \cite{Hosono:2007vf}. $G_{c}$ is the number of hypermultiplets becoming massless at the conifold point, and for the roots of $1-8704\varphi+65536\varphi^{2}$ this number is $1$. This can be obtained either from analysing the monodromies of an integral basis of periods for AESZ211, or by using the GLSM conjecture in \cite[p.64]{Hori:2011pd} and the Coulomb branch analysis of \cite[\S4]{Hori:2013gga}.

Relatedly, we require expansions about the apparent singularity $\varphi=1/1280$ to be regular and this fixes all $b^{\text{App}}_{k}$, which can be handled by the techniques of \cite{Hosono:2007vf}.

(C4): Regularity of $F_{g\geq2}^{\text{A-model}}$ in expansions about the second MUM-point $\varphi=\infty$ \cite{Huang:2006hq}. After the change of variables $\varphi=\frac{1}{2^{12}\phi^{2}}$, we can study expansions about $\phi=0$. This involves a new mirror map 
\begin{equation}
t_{\infty}=\frac{1}{2\pi\text{i}}\frac{\varpi_{1}^{H}}{\varpi_{0}^{H}},
\end{equation}
with the single-log period $\varpi_{1}^{H}=\varpi_{0}^{H}\log(\phi)+O(\phi^{2})$. We demand that $F_{g}(t_{\infty})=\left(\varpi_{0}^{H}(\phi)\right)^{2g-2}\mathcal{F}_{g}(\phi)\big|_{\phi=\phi\left(t_{\infty}\right)}$ is not singular. This is why the upper bound of the first sum in \eqref{eq:amb} is $g-1$.

These four sources of constraint are only sufficient for us to reach genus 2. We display the resulting GV invariants for $\widetilde{Y}_{S}$ below. 
\begin{equation}
\small \begin{array}{c|lll}
k& n^{(0)}_{k} & n^{(1)}_{k} & n^{(2)}_{k}\\\hline
1&4800& 40& 0 \\
2&3659760& 138040& 300 \\
3&5913955264& 687719624& 17294144 \\
4&14234845510032& 3822563543952& 333420453800 \\
5&42639772817609280& 21893828822263288& 4426893485286208 \\
6&146441283684684487984& 127259341551817959736& 48471533883636339148 \\
7&552474485663271113389248& 746262730264652547120744& 472084000467022945775488 \\
8&2232330007350486136774338192& 4402947440540209402758043536& 4251315859016204155367023352 \\
\end{array}
\end{equation}

A genus 2 result is nowhere near enough to be able to determine the generating function of MSW invariants. It turns out that computing the coefficient of $q^{-1/6}$ requires knowledge of a genus 9 invariant. We will set about arguing for new boundary conditions from the singular point $\phi=0$. 

Let us first turn to using our genus 2 topological string theory results as a probe of the $r\gg0$ phase of Hori--Knapp's model, and argue for the double cover structure that we previously deferred.

\subsection{Probing the $r\gg0$ phase with topological string theory}
\vskip-10pt
The aim here is to read off geometric data from the topological string computations. Since $\varphi=\infty$ is a MUM point, we expect an underlying Calabi-Yau geometry. This may be a smooth one-parameter Calabi-Yau threefold, or it may be something more complicated like the recently appreciated noncommutative resolutions / almost generic CY3 considered in \cite{Katz:2022lyl,Katz:2023zan,Schimannek:2025cok}.

For any such geometry, there will be an A-model prepotential of the form
\begin{equation}
\frac{1}{(2\pi\text{i})^{3}}F_{0}^{H}=-\frac{1}{6}\kappa_{111}t_{\infty}^{3}-\frac{1}{2}Y_{011}t_{\infty}^{2}+\frac{c_{2}}{24}t_{\infty}+\frac{1}{(2\pi\text{i})^{3}}\text{const}_{0}+O\left(\text{e}^{2\pi\text{i}t_{\infty}}\right).
\end{equation}
The triple intersection and second Chern numbers of our candidate CY3 appear here, at this stage treat these as unknown. We write the constant term of $F_{0}$ as $\text{const}_{0}$ to allow for the possibility that this is an Euler characteristic (as in \cite{Candelas:1990rm}), or an Euler characteristic corrected by the mechanisms identified in \cite{Katz:2022lyl}. 

This will provide a rational basis of periods $\Pi(\phi)$, via
\begin{equation}
\Pi(\phi(t_{\infty}))=\frac{\varpi_{0}(\phi(t_{\infty}))}{(2\pi\text{i})^{3}}\begin{pmatrix}
2F^{H}_{0}(t_{\infty})-t_{\infty}\partial_{t_{\infty}}F^{H}_{0}(t_{\infty})\\
t_{\infty}\partial_{t_{\infty}}F_{0}(t_{\infty})\\
1\\
t_{\infty}
\end{pmatrix}
\end{equation}
The corresponding change of basis is
\begin{equation}
\Pi^{H}(\phi)=\begin{pmatrix}
\frac{2\text{const}_{0}}{(2\pi\text{i})^{3}} & \frac{c_{2}}{24} & 0 & \kappa_{111}\\
\frac{c_{2}}{24} & -Y_{011} &-\kappa_{111} & 0\\
1  &0 &0 &0\\
 0 &1 &0 &0
\end{pmatrix}\varpi^{H}(\phi),
\end{equation}
where the Frobenius periods in expansion about $\phi=0$ are determined by the asymptotics\\ $\varpi^{H}_{j}(\phi)=\frac{1}{j!}\frac{1}{(2\pi\text{i})^{j}}\phi \log(\phi)^{j}+O(\phi^{2}\log(\phi)^{j})$.

Now we demand that the period vector $\Pi^{H}(\phi)$ undergo a rational monodromy transformation when continued in a loop around the conifold point $\phi=(3-2\sqrt{2})/4$. Some numerical work provides the following necessary condition:
\begin{equation}
\kappa_{111}=-\frac{20}{29}\frac{2\text{const}_{0}}{\zeta(3)}\,.
\end{equation}
We can gain more information from the Yukawa coupling. In the coordinate $\varphi$ this is 
\begin{equation}
C_{\varphi\varphi\varphi}=\frac{2(1-1280\varphi)}{\varphi^{3}(1-8704\varphi+65536\varphi^{2})},
\end{equation}
which is normalised such that the Candelas-de la Ossa--Green-Parkes formula \cite{Candelas:1990rm} provides the genus-0 instanton numbers of $\widetilde{Y}_{S}$ via
\begin{equation}
\widehat{C}_{ttt}\defineas\frac{1}{(2\pi\text{i})^{3}}\frac{1}{\varpi_{0}^{2}}\left(\frac{\text{d}\varphi}{\text{d}t}\right)^{3}C_{\varphi\varphi\varphi}\big|_{\varphi=\varphi(t)}=\kappa_{111}^{\widetilde{Y}_{S}}+\sum_{k=1}^{\infty}n^{(0)}_{k}\frac{k^{3}\text{e}^{2\pi\text{i}kt}}{1-\text{e}^{2\pi\text{i}kt}}.
\end{equation}
Now we will re-expand this same Yukawa coupling about $\phi=0$, in order to learn about $\kappa_{111}$ of the geometry associated to $\varphi=\infty$. This goes as follows:
\begin{equation}\begin{aligned}
\widehat{C}_{t_{\infty}t_{\infty}t_{\infty}}&=\frac{1}{(2\pi\text{i})^{3}}\frac{1}{\left(\eta \varpi_{0}^{H}\right)^{2}}\left(\frac{\text{d}\phi}{\text{d}t_{\infty}}\right)^{3}C_{\phi\phi\phi}\\
&=\frac{1}{(2\pi\text{i})^{3}}\frac{1}{\left(\eta \varpi_{0}^{H}\right)^{2}}\left(\frac{\text{d}\phi}{\text{d}t_{\infty}}\right)^{3}\left(\frac{\text{d}\varphi}{\text{d}\phi}\right)^{3}C_{\varphi\varphi\varphi}\\
&=\frac{2^{8}\cdot5}{\eta^{2}}+O\left(\text{e}^{2\pi\text{i}t_{\infty}}\right)\quad\implies\quad\kappa_{111}=\frac{2^{8}\cdot5}{\eta^{2}}.
\end{aligned}\end{equation}
Note that we have had to allow for the presence of a nontrivial change of K{\"a}hler gauge, by a complex number $\eta$ that we will also have to determine (as occurred in \cite{Hosono:2011np}).

Now we re-expand the genus 2 A-model free energy, which we already obtained without assuming anything about $\phi=0$ except regularity of $F_{g}$. This provides
\begin{equation}
F_{g}(t_{\infty})\equiv\text{const}_{2}+O\left(\text{e}^{2\pi\text{i}t_{\infty}}\right)=\eta^{2}\frac{-13}{2^{10}\cdot3^{2}\cdot5}+O\left(\text{e}^{2\pi\text{i}t_{\infty}}\right).
\end{equation}
To proceed, we will recall some details from the results of \cite{Katz:2022lyl}. Suppose that the point $\phi=0$ is a noncommutative MUM point, in the sense of \cite{Katz:2022lyl}, and suppose further that the underlying non-K{\"a}hler resolution $\widehat{X}$ resolves $m_{s}$ nodal singularities of $X$ with exceptional curves that are 2-torsion. In this case, the constant terms at genus 0 and 2 (from \cite[\S3.6]{Katz:2022lyl}) are
\begin{equation}
\text{const}_{0}=\left(\frac{\chi\left(\widehat{X}\right)}{2}+\frac{3}{4}m_{s}\right)\zeta(3),\qquad\text{const}_{2}=\frac{2\chi\left(\widehat{X}\right)-12m_{s}}{11520}.
\end{equation}

We would like to solve for $\eta, \kappa_{111}, m_{s},$ and $\chi\left(\widehat{X}\right)$. Currently we have listed three equations involving these four unknowns. To close things up we shall make a guess that $\chi\left(\widehat{X}\right)=\chi\left(\widetilde{Y}_{S}\right)=-44$. We make this guess on the basis of a similar equality holding for the other known examples of NCRs (like $\widehat{X}$ by assumption) with smooth threefold duals (like $\widetilde{Y}_{S}$ in this case). The number $\chi\left(\widehat{Y}_{S}\right)$ equals the Witten index of the GLSM, which must be constant across phases. The guess, from comparison with similar examples, is that $\chi\left(\widehat{X}\right)$ in the constant term formulae above can be replaced with the Witten index.

It then remains to solve:
\begin{equation}\label{eq:system}
\begin{matrix}
\kappa_{111}=-\frac{20}{29}\left(-44+\frac{3}{2}m_{s}\right)\\[10pt]
\kappa_{111}=\frac{2^{8}\cdot5}{\eta^{2}}\\[10pt]
\frac{2(-44)-12m_{s}}{11520}=\eta^{2}\frac{-13}{2^{10}\cdot3^{2}\cdot5}
\end{matrix}\quad\implies\quad\begin{matrix}
\kappa_{111}=20\\[10pt]
\eta^{2}=8\\[10pt]
m_{s}=10
\end{matrix},
\end{equation}
where we discard the solution with non-integer $\kappa_{111}$. 

We can also compute the genus-1 free energy by using boundary data coming from the conifold points \cite{Gopakumar:1997dv} and MUM point $\varphi=0$ (where BPS expansions provide genus-1 invariants of $\widetilde{Y}_{S}$). By re-expanding this about $\phi=0$, in a manipulation analogous to \cite[eq. 3.37]{Knapp:2025hnf}, we can read off $c_{2}=44$.

As required, $c_{2}=44$ and $\kappa_{111}=20$ are the numbers that we already computed for $X_{\text{def}}$ in \sref{sect:DCgeometry}. 

We have also reproduced the number of nodes 10, which appeared in the phase analysis of Hori--Knapp's model as the number of nodes on the determinant locus $D$. We also remark that\\ $\chi(\widehat{X})-m_{s}\chi(\mathbb{P}^{1})=-44-10*2=-64$ reproduces the Euler characteristic $-64$ of $X_{\text{def}}$.

This computations above give justification for our assumption that Hori--Knapp's $r\gg0$ phase is a double cover. In fact, the genus 2 constant term matching with the expectation from \cite[\S3.6]{Katz:2022lyl} suggests a singular double cover with 10 nodes, lacking any global crepant K{\"a}hler resolution, that can be noncommutatively resolved. This provides the following new boundary condition:

(C5): Now we impose that in expansions about $\phi=0$ the A-model free energies have a constant term \cite[\S3.6]{Katz:2022lyl}
\begin{equation}
\text{const}_{g}=(-1)^{g-1}\frac{B_{2g}B_{2g-2}}{2g(2g-2)(2g-2)!}\left(\frac{\chi\left(\widehat{X}\right)}{2}+\left(1-2^{2g-2}\right)m_{s}\right).
\end{equation}
This provides one new boundary condition at each genus, constraining the holomorphic anomaly. It then becomes possible to compute free energies up to genus 5 for $\widetilde{Y}_{S}$, and integral GV invariants for $\widetilde{Y}_{S}$ are obtained in the BPS expansion about $\varphi=0$. 

We can go even further. In the theory of topological strings probing noncommutative resolutions put forward in \cite{Katz:2022lyl}, a new class of integer invariants was uncovered. This leads to:

(C6): The BPS expansion about $\phi=0$ encodes integer-valued torsion-refined GV invariants $n^{(g)}_{\beta,k}$ \cite{Schimannek:2021pau,Katz:2022lyl}, by
\begin{equation}
F^{\text{All genus}}(\lambda,t_{\infty})=\sum_{g=0}^{\infty}\lambda^{2g-2}F_{g}(t_{\infty})=\sum_{g=0}^{\infty}\sum_{\beta}\sum_{m=1}^{\infty}\frac{n^{(g)}_{\beta,0}+(-1)^{m}n^{(g)}_{\beta,1}}{m}\left(2\sin\left(\frac{m\lambda}{2}\right)\right)^{2g-2}\text{e}^{2\pi\text{i}m\beta\,t_{\infty}},
\end{equation}
and the invariants $n^{(g)}_{\beta,0},\,n^{(g)}_{\beta,\,1}$ themselves obey Castelnuovo vanishing \eqref{eq:Castelnuovo} with a triple intersection number $\kappa_{111}=20$. 

Here, the expectation is that in the Hori--Knapp model, expanding $F_{g}$ about $\varphi=\infty$ gives the above combination of the integer invariants $n^{(g)}_{\beta,l}$, with the phase factors $(-1)^{l}$ provided by a nontrivial B-field background that is expected to emerge in the $r\gg0$ phase \cite{Katz:2022lyl}.

In order to compute the $n^{(g)}_{\beta,l}$ exactly, we need to expand in the same Calabi-Yau background with the B-field turned off. This corresponds to an entirely different string model, with a different Picard--Fuchs operator. Without the B-field, the discrete torsion mechanism does not obstruct deformations that smooth away the 10 nodes. Because the topological A-model is deformation invariant, it suffices then to consider topological string theory on $X_{\text{def}}$. This means that the refined invariants must obey $n^{(g)}_{k,0}+n^{(g)}_{k,1}=n^{(g)}_{k}(X_{\text{def}})$. 

Since we already computed the GV invariants for $X_{\text{def}}$ in our Appendix \eqref{eq:aesz18GV}, we can now use our expansions about $\varphi=0$ (where the standard GV formula does not provide integers) to obtain the following torsion-refined GV invariants for $\widehat{X}$. 

\begin{equation}
\small \begin{array}{c|llll}
k & n^{(0)}_{k,0} & n^{(1)}_{k,0} & n^{(2)}_{k,0} & n^{(3)}_{k,0} \\\hline 
1 & 40& 0& 0& 0\\
2 & 496& 0& 0& 0\\
3 & 3640& 1040& 0& 0\\
4 & 72100& 31961& -56& 0\\
5 & 1324832& 1188768& 1160& 0\\
6 & 32000912& 43091016& 949136& -40\\
7 & 801416440& 1619372640& 108163000& 385280\\
8 & 22099908356& 61423680713& 8819558220& 167874082\\
9 & 634883837840& 2364922252320& 605113671200& 31121821520\\
10 & 19110483641920& 91907857731648& 37614844178784& 3906467797496\\
11 & 593422186014360& 3603110572574320& 2188721985986560& 392898429393232\\
12 & 18961839351750540& 142229951037765787& 121544506013643568& 34170456121846952\\
13 & 619803564657744080& 5648001649453958240& 6518021089078143136& 2680905407058463984\\
14 & 20666972453278732176& 225419188994493321208& 340221153472165157440& 194744572827955769032
\end{array}
\end{equation}

\begin{equation}
\small \begin{array}{c|llll}
k & n^{(0)}_{k,1} & n^{(1)}_{k,1} & n^{(2)}_{k,1} & n^{(3)}_{k,1} \\\hline
1 & 40& 0& 0& 0\\
2 & 284& 28& 0& 0\\
3 & 3640& 1040& 0& 0\\
4 & 63900& 33496& 0& 0\\
5 & 1324832& 1188768& 1160& 0\\
6 &  31250868& 43343988& 928212& 476\\
7 & 801416440& 1619372640& 108163000& 385280\\
8 & 21999941564& 61471838984& 8812423340& 168167736\\
9 & 634883837840& 2364922252320& 605113671200& 31121821520\\
10 & 19094049728688& 91917608584624& 37612998706320& 3906555296080\\
11 & 593422186014360& 3603110572574320& 2188721985986560& 392898429393232\\
12 & 18958747888104500& 142231953466959352& 121544156172227560& 34170431837480904\\
13 & 619803564657744080& 5648001649453958240& 6518021089078143136& 2680905407058463984\\
14 & 20666334014625921364& 225419586885586765532& 340221129413069140400& 194744538769090970364
\end{array}
\end{equation}

We are not able to compute torsion-refined GV invariants at higher genera than 3, due to a lack of a result for AESZ18 beyond this genus. 

But we do not need to explicitly compute any torsion refined GV invariants in order to abuse the new boundary condition provided by their Castelnuovo vanishing in (C6).

\subsection{GV invariants for $\widetilde{Y}_{S}$ up to genus 18}
\vskip-10pt
By combining the boundary conditions (C1-C6), we can reach genus 18. Here are the invariants, for use in the subsequent section on MSW invariants.

\begin{equation}
\small \begin{array}{c|lll}
k& n^{(0)}_{k} & n^{(1)}_{k} & n^{(2)}_{k}\\\hline
1&4800& 40& 0 \\
2&3659760& 138040& 300 \\
3&5913955264& 687719624& 17294144 \\
4&14234845510032& 3822563543952& 333420453800 \\
5&42639772817609280& 21893828822263288& 4426893485286208 \\
6&146441283684684487984& 127259341551817959736& 48471533883636339148 \\
7&552474485663271113389248& 746262730264652547120744& 472084000467022945775488 \\
8&2232330007350486136774338192& 4402947440540209402758043536& 4251315859016204155367023352 \\
\end{array}
\end{equation}

\begin{equation}
\small \begin{array}{c|llll}
k& n^{(3)}_{k} & n^{(4)}_{k} & n^{(5)}_{k} & n^{(6)}_{k}\\\hline
1& 0& 0& 0& 0\\
2 & 1& 0& 0& 0\\
3 & 58544& -160& 0& 0\\
4 & 9480850168& 30622784& -354531& 888\\
5 & 406569290921664& 15219789859776& 131243944328& -246882976\\
6 & 9793694632020803965& 1058243144528455280& 55810750179194214& 1119768390835516
\end{array}
\end{equation}

\begin{equation}
\small \begin{array}{c|llll}
k& n^{(7)}_{k} & n^{(8)}_{k} & n^{(9)}_{k} & n^{(10)}_{k}\\\hline
3 & 0& 0& 0& 0\\
4 & 8& 0& 0& 0\\
5 & 13905856& -222576& 400& 0\\
6 & 5445936028035& 35162135736& -1849521358& 65665420\\
7 & 14140500179940847376& 217494801018510112& 1088862000488256& -6649760189440
\end{array}
\end{equation}

\begin{equation}
\small \begin{array}{c|llll}
k& n^{(11)}_{k} & n^{(12)}_{k} & n^{(13)}_{k} & n^{(14)}_{k}\\\hline
5 & 0& 0& 0& 0\\
6 & -1086315& 1912& 16& 0\\
7 & 606632315640& -38171813056& 1649136512& -42970960\\
8 & 608316624721100310& 3969857319214876& -395649302949045& 37972190714804\\
\end{array}
\end{equation}

\begin{equation}
\small \begin{array}{c|llll}
k& n^{(15)}_{k} & n^{(16)}_{k} & n^{(17)}_{k} & n^{(18)}_{k}\\\hline
6 & 0& 0& 0& 0\\
7 & 509856& -800& 0& 0\\
8 & -2886588891734& 166095079056& -6777651065& 175202672\\
9 & 452093078390658104& -60788862495879504& 6954061257491768& -662827795133632
\end{array}
\end{equation}

\section{A new example of Abelian D4D2D0 invariants}\label{sect:D4D2D0}
\vskip-15pt
Now that we have secured GV invariants for $\widetilde{Y}_{S}$ up to genus 18, let us set about computing new Abelian MSW invariants. The setup for this problem was reviewed by one of the present authors in \cite{McGovern:2024kno}, which closely followed the paper \cite{Alexandrov:2023zjb} that first employed the new wall-crossing formulae of Feyzbakhsh \cite{Feyzbakhsh:2022ydn} to the MSW problem.

\subsection{Reviewing the setup for MSW invariants}
\vskip-10pt
Recall that we wish to compute DT invariants for objects $E$ in the derived category of coherent sheaves on $\widetilde{Y}_{S}$. Such an object $E$ is conveniently labelled by its Mukai vector $\gamma(E)$, expanded following \cite{Alexandrov:2010ca}:
\begin{equation}\label{eq:Mukai}
\gamma(E)=\text{Ch}(E)\sqrt{\text{Td}(\widetilde{Y}_{S})}=p^{0}+p^{i}e_{i}-q_{i}e^{i}+q_{0}e_{\widetilde{Y}_{S}},
\end{equation}
with $1,e_{i},e^{i},e_{\widetilde{Y}_{S}}$ generating the even cohomologies of $\widetilde{Y}_{S}$. This provides the D6, D4, D2, D0 charges $p^{0}$, $p^{i}$, $q_{i}$, $q_{0}$ respectively.

We overkill by writing this equation \eqref{eq:Mukai} for multiparameter examples, with $1\leq i\leq b_{2}(\widetilde{Y}_{S})$, even though we have a one-parameter example with $b_{2}(\widetilde{Y}_{S})=1$. Here we only consider vanishing D6 charge $p^{0}=0$.

There is a spectral flow operation, giving an autoequivalence of the derived category for each choice of integer vector $k^{i}$. This acts by
\begin{equation}\begin{aligned}
p^{0}&\mapsto p^{0},\\[5pt]
p^{i}&\mapsto p^{i}+k^{i}p^{0},\\[5pt]
q_{i}&\mapsto q_{i}-\kappa_{ijk} k^{j}p^{k}-\frac{1}{2}\kappa_{ijk}k^{j}k^{k}p^{0},\\[5pt]
q_{0}&\mapsto q_{0}-k^{i}q_{i}+\frac{1}{2}\kappa_{ijk}k^{i}k^{j}p^{k}+\frac{1}{6}\kappa_{ijk}k^{i}k^{j}k^{k}p^{0}.
\end{aligned}\end{equation}
In our case with $p^{0}=0$, this operation leaves invariant the D4 charge $p^{i}$. it also leaves invariant
\begin{equation}
\hat{q}_{0}\defineas q_{0}-\frac{1}{2}\kappa^{ij}q_{i}q_{j},\quad\text{with $\kappa^{ij}$ the inverse of the quadratic form }\kappa_{ij}=\kappa_{ijk}p^{k}.
\end{equation}
The quadratic form $\kappa_{ij}$ on the lattice $\Lambda=H_{4}(\widetilde{Y}_{S},\mathbb{Z})$ embeds $\Lambda$ into its dual lattice $\Lambda^{*}=H_{2}(\widetilde{Y}_{S},\mathbb{Z})$, allowing a quotient $\Lambda^{*}/\Lambda$ with $|\text{Det}\left[\kappa_{ijk}p^{k}\right]|$ elements. The previous spectral flow operation, in the case $p^{0}=0$, also leaves invariants the classes of the glue vectors $\mu\in\Lambda^{*}/\Lambda$ with components
\begin{equation}
\mu_{i}\defineas q_{i}-\frac{1}{2}\kappa_{ijk}p^{j}p^{k}.
\end{equation}

Our physical motivation is the construction of black holes in M-theory compactification on $\widetilde{Y}_{S}\times S^{1}$, as in \cite{Maldacena:1997de}. A single M5 brane can be wrapped on a divisor $\mathcal{D}_{\mathbf{p}}$ defined by choosing $p^{i}$. The worldvolume theory of this fivebrane can be reduced along $\mathcal{D}_{\mathbf{p}}$, leaving a 2d $\mathcal{N}=(0,4)$ SCFT on $S^{1}\times\mathbb{R}^{\text{time}}$. The state counts in this 2d SCFT are anticipated to give the degeneracies of black holes in 4d that have D4 charges $p^{i}$ and no D6 charge (with the D0, D2 charges corresponding to charged states in the reduced M5 worldvolume theory).

The spectral flow symmetry offers significant simplification, since the state count for fixed $\mu_{i},\,\hat{q}_{0}$ is constant under spectral flow. One needs only label the D4 charge $p^{i}$ and these invariants. In our case (one-parameter CY3 and irreducible divisor) the D4 charge has a single component $p=1$, so we are interested in obtaining the generating function 
\begin{equation}\label{eq:h1mu}
h_{1,\mu}(\tau)=\sum_{\hat{q}_{0}\leq \hat{q}_{0}^{\text{max}}}\Omega_{1,\mu}(\hat{q}_{0})\text{q}^{-\hat{q}_{0}}.
\end{equation}
Because our divisor is irreducible, we do not need to distinguish between the rational DT invariant $\Omega_{1,\mu}(\hat{q}_{0})$ and integer DT invariant $\overline{\Omega}_{1,\mu}(\hat{q}_{0})$, where for general divisors the latter invariants gives an integral refinement of the former \cite{Joyce:2008pc}.

The modular symmetries of 2d SCFTs are also very powerful, forcing that the partition function collecting these state counts be a modular form. This expectation should actually be replaced with mock modularity when $\mathcal{D}_{\mathbf{p}}$ is reducible \cite{Alexandrov:2018lgp,Alexandrov:2016tnf,Alexandrov:2017qhn}, but that does not apply to us (unlike \cite{Alexandrov:2023ltz}). Concretely, as in \cite{Gaiotto:2006wm,Gaiotto:2007cd}, $h_{1,\mu}(\tau)$ should be a vector valued modular form of weight $-1-b_{2}(\widetilde{Y}_{S})/2=-3/2$, and $PSL(2,\mathbb{Z})$ transformation law
\begin{equation}
h_{\mathbf{p},\mathbf{\mu}}(\gamma(\tau))=(c\tau+d)^{-1-b_{2}/2}\sum_{\mathbf{\nu}\in\Lambda^{*}/\Lambda}M(\gamma)_{\mathbf{\mu}}^{\phantom{+}\mathbf{\nu}}h_{\mathbf{p},\mathbf{\nu}}(\tau).
\end{equation}
Here $\gamma={\tiny\begin{pmatrix}
a&b\\c&d
\end{pmatrix}}\in SL(2,\mathbb{Z})$ acts on the upper half plane by $\gamma(\tau)=\frac{a\tau+b}{c\tau+d}$. The representation $M:PSL(2,\mathbb{Z})\rightarrow GL(|\Lambda^{*}/\Lambda|)$ is defined by the images of the generators $S={\tiny\begin{pmatrix}
0&-1\\1&\phantom{-}0
\end{pmatrix}}$ and $T={\tiny\begin{pmatrix}
1&1\\0&1
\end{pmatrix}}$ of $SL(2,\mathbb{Z})$, these are
\begin{equation}\begin{aligned}
M(T)_{\mathbf{\mu}}^{\phantom{+}\mathbf{\nu}}&\;=\;\text{e}^{\pi\text{i}\left[(\mu_{i}+\frac{1}{2}\kappa_{ik}p^{k})\kappa^{ij}(\mu_{j}+\frac{1}{2}\kappa_{jl}p^{l})+\frac{1}{12}(c_{2})_{i}p^{i}\right]}\delta_{\mathbf{\mu}}^{\phantom{+}\mathbf{\nu}}\\[5pt]
M(S)_{\mathbf{\mu}}^{\phantom{+}\mathbf{\nu}}&\;=\;\frac{(-1)^{\chi_{\mathcal{D}_{\mathbf{p}}}}}{\sqrt{|\Lambda^{*}/\Lambda|}}\text{e}^{(b_{2}-2)\frac{\pi\text{i}}{4}\mu_{i}\kappa^{ij}\nu_{j}-2\pi\text{i}},
\end{aligned}\end{equation}
which features 
\begin{equation}
\chi_{\mathcal{D}_{\mathbf{p}}}=\chi(\mathcal{O}(\mathcal{D}_{\mathbf{p}}))=\frac{1}{6}\kappa_{ijk}p^{i}p^{j}p^{k}+\frac{1}{12}(c_{2})_{i}p^{i},
\end{equation}
which is distinct from the other important quantity
\begin{equation}
\chi(\mathcal{D}_{\mathbf{p}})=\kappa_{ijk}p^{i}p^{j}p^{k}+(c_{2})_{i}p^{i}.
\end{equation}
The summation in \eqref{eq:h1mu} features an upper bound $\hat{q}_{0}\leq \hat{q}_{0}^{\text{max}}=\chi(\mathcal{D}_{\mathbf{p}})/24$. This can be seen as a unitary bound in the MSW SCFT, with a rigorous vanishing result giving this bound (for CY3 with Picard group $\mathbb{Z}$) in \cite{Toda:2011aa}.

By virtue of this bound and also the quantisation conditions, we have that $\Omega_{\mathbf{p},\mathbf{\mu}}(\hat{q}_{0})$ can only be nonvanishing for 
\begin{equation}
\hat{q}_{0}=\Delta_{\mathbf{\mu}}-n,\quad n\in\mathbb{N}_{0},\qquad \text{where}\quad \Delta_{\mathbf{\mu}}=\frac{\chi(\mathcal{D}_{\mathbf{p}})}{24}-\text{Fr}\left(\frac{\kappa^{ij}\mu_{i}\mu_{j}+\mu_{i}p^{i}}{2}\right),\quad \text{Fr}(x)=x-\lfloor x\rfloor.
\end{equation}
So we rewrite \eqref{eq:h1mu} as in \eqref{eq:h1intro}, 
\begin{equation}
h_{\mathbf{p},\mathbf{\mu}}(\tau)=\sum_{n\geq0}\Omega_{\mathbf{p},\mathbf{\mu}}(\Delta_{\mathbf{\mu}}-n)\text{q}^{-\Delta_{\mathbf{\mu}}+n}.
\end{equation}
For our example at hand, $\widetilde{Y}_{S}$, some relevant numbers are as follows. There are two independent glue vectors with one component: $\mathbf{\mu}\in\{0,1\}$. We have $\chi_{\mathcal{D}_{p}}=2$, and $\chi(\mathcal{D}_{\mathbf{p}})=22$. We also have $\Delta_{0}=11/12$, $\Delta_{1}=1/6$.

Because the negative-weight vector-valued modular forms that we consider cannot be holomorphic, and obey the unitarity bound, they belong to finite dimensional spaces of modular forms with the appropriate transformation law with the dimension bounded by the number of polar terms (in this case 2). Let us now turn to fixing two such terms.

\subsection{Formulae that compute MSW invariants, and computing $\Omega_{1,0}(11/12)=-2$}
\vskip-5pt
Firstly, the most polar term can quickly be determined. It is given by \cite[A.21 and eq. 4.7]{Alexandrov:2023zjb}
\begin{equation}\label{eq:most}
\Omega_{\mathbf{p},\mathbf{0}}\left(\frac{\chi(\mathcal{D}_{\mathbf{p}})}{24}\right)=(\# H^{2}(\widetilde{Y}_{S},\mathbb{Z})_{\text{Torsion}})^{2}(-1)^{1+\chi_{\mathcal{D}_{\mathbf{p}}}}\chi_{\mathcal{D}_{\mathbf{p}}}.
\end{equation} 
In our case this formula above returns $\Omega_{1,0}\left(\frac{11}{12}\right)=(1)^{2}(-1)^{1+2}(2)=-2$. This is the $-2$ in \eqref{eq:h1intro}.

Moving on to computing other terms in $h_{1,\mathbf{\mu}}$, we will make use of Feyzbakhsh's wall-crossing formula. The statement of this theorem is quite lengthy, we refer to \cite[\S4.2]{Alexandrov:2023zjb} for details.

We will take a heavily simplistic but practical exposition. Seeking to compute $\Omega_{1,\mathbf{\mu}}(\hat{q}_{0})$, define for each $k\in\mathbb{Z}$
\begin{equation}
(Q_{k},m_{k})=\left(\mu+k\kappa_{111}\,,\,\frac{\chi(\mathcal{D}_{1})}{24}-\hat{q}_{0}-\frac{1}{2\kappa_{111}}Q_{k}^{2}-\frac{1}{2}Q_{k}\right)\in\mathbb{Z}_{+}\times\mathbb{Z}.
\end{equation}

Then for each $k\in\mathbb{Z}$ such that 
\begin{equation}\label{eq:kmin}
f\left(Q_{k}/\kappa_{111}\right)<-\frac{-3m_{k}}{2Q_{k}}
\end{equation} 
(see \cite[eq. 4.10]{Alexandrov:2023zjb} for the piecewise definition of the function $f$), the sought invariant equals
\begin{equation}\label{eq:Feyz}
\Omega_{1,\mu}(\hat{q}_{0})=\frac{(-1)^{m_{k}+Q_{k}-\chi_{\mathcal{D}_{1}}}}{m_{k}+Q_{k}-\chi_{\mathcal{D}_{1}}}\left[\text{PT}(Q_{k},m_{k})-\sum_{(Q',m')\neq(0,0)}(-1)^{\chi(Q',m')}\chi(Q',m')\text{PT}(Q',m')\Omega_{1,Q_{k}-Q'}(\hat{q}_{0}')\right].
\end{equation}
There is a lot of notation to define here:

$\circ$ $\hat{q}_{0}'=m'-m_{k}-\frac{1}{2\kappa_{111}}(Q'-Q_{k})^{2}-\frac{1}{2}(Q+Q')+\frac{\chi(\mathcal{D}_{1})}{24}$.

$\circ$ $\chi(Q',m')=m_{k}-m'+Q_{k}+Q'-\chi_{\mathcal{D}_{1}}$.

$\circ$ The sum ranges over
\begin{equation}\begin{aligned}
0&\leq \;Q'\; \leq Q_{k}+\kappa_{111}\left(\frac{1}{2}+\frac{3m_{k}}{2Q_{k}}\right),\\[5pt]
-\frac{Q'^{2}}{2\kappa_{111}}-\frac{Q'}{2}&\leq \;m'\;\leq m_{k}+\frac{1}{2\kappa_{111}}(Q-Q')^{2}+\frac{1}{2}(Q+Q').
\end{aligned}\end{equation}

This offers a recursive method for computing the $\Omega_{1,\mu}(\hat{q}_{0})$, provided one knows the necessary Pandharipande--Thomas invariants $\text{PT}(Q,m)$. In practice these are obtained from the Gopakumar-Vafa invariants $n^{(g)}_{\beta}$ using the MNOP relation \cite{Maulik:2003rzb,Maulik:2004txy}, so this method's success depends on knowing the GV invariants to a sufficiently high genus.

We use the following form of the MNOP relation due to \cite{Pandharipande:2011jz}, to obtain PT invariants from the $n^{(g)}_{Q}$ found by solving the holomorphic anomaly equations: 
\begin{equation}
\sum_{Q,n}\text{PT}(Q,n)Y^{Q}\text{q}^{n}=\text{PE}\left[\sum_{Q>0}\sum_{g=0}^{g_{\text{max}}(Q)}(-1)^{g-1}n^{(g)}_{Q}(1-x)^{2g-2}x^{1-g}y^{Q}\right](-\text{q},Y)
\end{equation}
where the plethystic exponential is defined by
\begin{equation}
\text{PE}[f(x,y)](X,Y)=\exp\left(\sum_{k=1}^{\infty}\frac{1}{k}f\left(x^{k},y^{k}\right)\right)\bigg|_{(x,y)=(X,Y)}.
\end{equation}
The upper bound in the sum, $g_{\text{max}}(Q)$, is the greatest genus for which $n^{(g)}_{Q}\neq0$ \cite{doan2026gopakumar,ionel2013gopakumar}.

\subsection{Computing $\Omega_{1,1}(1/6)=80$, so determining $h_{1,\mu}(\tau)$}
\vskip-5pt
For this invariant in this example, the minimum $k$ allowed by \eqref{eq:kmin} $k_{\text{min}}=2$. With this value of $k$, we find that the correcting sum over $(Q',m')$ in \eqref{eq:Feyz} vanishes, leaving us with
\begin{equation}
\Omega_{1,1}(1/6)=\frac{(-1)^{m_{k}+Q_{k}-\chi_{\mathcal{D}_{1}}}}{m_{k}+Q_{k}-\chi_{\mathcal{D}_{1}}}\text{PT}(Q_{k},m_{k})\bigg|_{(Q_{k},m_{k})=(5,-8)} = \frac{n^{(9)}_{5}}{5}.
\end{equation} 
Consulting our tables of GV invariants (elevated to genus 9 and beyond only by incorporating boundary data from the Hori-Knapp model's NCR phase), we have $n^{(9)}_{5}=400$. This gives us
\begin{equation}
\Omega_{1,1}(1/6)= 80.
\end{equation} 
Combined with our earlier result $\Omega_{1,0}(11/12)=-2$ from \eqref{eq:most}, this completely determines the modular form $h_{1,\mu}(\tau)$.

Modularity then provides the remaining terms in both q-series of \eqref{eq:h1intro}. 

We can also provide this modular result in a closed form, using the overcomplete basis of modular forms provided in \cite{Alexandrov:2022pgd}. (see \cite{McGovern:2024kno} for the notation used here). Using Eisenstein series $E_{4}$, $E_{6}$, theta functions $\theta^{(2)}_{\mu}$, and the Serre derivative $D$; each given in locations cited, the result is

\begin{equation}\label{eq:h1closed}
h_{1,\mu}(\tau)=\frac{1}{\eta(\tau)^{28}}\left(\left(\frac{E_{6}(\tau)^{2}}{18}+\frac{E_{4}(\tau)^{3}}{9}\right)\theta^{(2)}_{\mu}(\tau)+4E_{4}E_{6}D\left[\theta^{(2)}_{\mu}(\tau)\right]\right).
\end{equation}

\subsection{Making checks}
\subsubsection{Recomputing $\Omega_{1,0}(11/12)=-2$}
\vskip-5pt
Although we already obtained this invariant using \eqref{eq:most}, we can also recover it (from our known GV invariants) from \eqref{eq:Feyz} by taking $k=k_{\text{min}}=2$ and $k=3$. These computations respectively provide
\begin{equation}
-2=\Omega_{1,0}(11/12)=-\frac{n^{(7)}_{4}}{4}
\end{equation}
and
\begin{equation}
-2=\Omega_{1,0}(11/12)=-\frac{n^{(13)}_{6}}{8}.
\end{equation}
Happily, we find perfect agreement with the GV invariants $n^{(7)}_{4}=8$ and $n^{(13)}_{6}=16$ that we independently computed by solving the holomorphic anomaly equations.

When we turn to applying \eqref{eq:Feyz} with $k=4$, we get
\begin{equation}
-2=\Omega_{1,0}(11/12)=-\frac{n^{(21)}_{8}}{14}.
\end{equation}
This cannot be checked against our GV computations because we only reached genus 18. Instead we view this computation as providing us with the new invariant
\begin{equation}
n^{(21)}_{8}=-28.
\end{equation}
Similar computations with higher values of $k$ will produce new such invariants at increasingly higher genera.

\subsubsection{Recomputing $\Omega_{1,0}(-1/12)=328$}
\vskip-5pt
Now, for the first time in this paper, we will compute a nonpolar term using \eqref{eq:Feyz} and find that the modularity prediction is correct. 

This case has $k_{\text{min}}=3$. The summation range for the corrections in \eqref{eq:Feyz} includes $(Q',m')=(0,1)$ but $\text{PT}(0,1)=0$ so this does not affect anything. We obtain
\begin{equation}
\Omega_{1,0}(-1/12)=\frac{(-1)^{m_{k}+Q_{k}-\chi_{\mathcal{D}_{1}}}}{m_{k}+Q_{k}-\chi_{\mathcal{D}_{1}}}\text{PT}(Q_{k},m_{k})\bigg|_{(Q_{k},m_{k})=(6,-11)} = \frac{1}{7}\left(24n^{(13)}_{6}+n^{(12)}_{6}\right).
\end{equation}
Our previously computed GV invariants $n^{(12)}_{6}=1912$ and $n^{(13)}_{6}=16$ lead to $\frac{1}{7}\left(24n^{(13)}_{6}+n^{(12)}_{6}\right)=328$, agreeing with the modularity result displayed in \eqref{eq:h1intro}, and the check is passed.

We can also try to compute this invariant using \eqref{eq:Feyz} with $k=4$. This leads to a prediction $328=\frac{1}{13}\left(40n^{(21)}_{8}+n^{(20)}_{8}\right)$. Combined with our previous result for $n^{(21)}_{8}$, this provides a previously unknown invariant
\begin{equation}
n^{(20)}_{8}=3144.
\end{equation}

\subsubsection{Recomputing $\Omega_{1,1}(1/6)=80 $}
\vskip-5pt
We already computed this invariant with $k=k_{\text{min}}=2$, in order to fix $h_{1,\mu}(\tau)$. Let us now compute it again with $k=3$. Here \eqref{eq:Feyz} returns
\begin{equation}
\Omega_{1,0}(1/6)=\frac{(-1)^{m_{k}+Q_{k}-\chi_{\mathcal{D}_{1}}}}{m_{k}+Q_{k}-\chi_{\mathcal{D}_{1}}}\text{PT}(Q_{k},m_{k})\bigg|_{(Q_{k},m_{k})=(7,-15)} = -\frac{n^{(16)}_{7}}{10}.
\end{equation}
We already computed $n^{(16)}_{7}=-800$, and the check is passed.

\subsubsection{Recomputing $\Omega_{1,1}(-5/6)=53984 $}
\vskip-5pt
In this case $k_{\text{min}}=3$. With this value of $k$, the summation range again allows the possibility of a correction with $(Q',m')=(0,1)$ but $\text{PT}(0,1)=0$ precludes this. So \eqref{eq:Feyz} returns
\begin{equation}
\Omega_{1,0}(-5/6)=\frac{(-1)^{m_{k}+Q_{k}-\chi_{\mathcal{D}_{1}}}}{m_{k}+Q_{k}-\chi_{\mathcal{D}_{1}}}\text{PT}(Q_{k},m_{k})\bigg|_{(Q_{k},m_{k})=(7,-14)} = \frac{1}{9}\left(30n^{(16)}_{7}+n^{(15)}_{7}\right).
\end{equation}
We already computed $n^{(16)}_{7}=-800$ and $n^{(15)}_{7}=509856$ by solving the holomorphic anomaly equations, and the check $\frac{1}{9}\left(30n^{(16)}_{7}+n^{(15)}_{7}\right)=53984$ is passed with flying colours.

\subsubsection{Recomputing $\Omega_{1,1}(-11/6)=3630304 $}
\vskip-5pt
We continue the nonpolar expedition, and produce a third check of a nonpolar term.

For this invariant, $k_{\text{min}}=3$. The correcting sum includes a term with $(Q',m')=(1,0)$, and with $\text{PT}[1,0]=n^{(1)}_{1}=40\neq0$ we can expect it to contribute. \eqref{eq:Feyz} produces
\begin{equation}\begin{aligned}
&\Omega_{1,0}(-11/6)=\frac{(-1)^{m_{k}+Q_{k}-\chi_{\mathcal{D}_{1}}}}{m_{k}+Q_{k}-\chi_{\mathcal{D}_{1}}}\bigg(\text{PT}(Q_{k},m_{k})\\
&\phantom{Baba Booey}-(-1)^{m_{k}+Q_{k}+1-\chi_{\mathcal{D}_{1}}}(m_{k}+Q_{k}+1-\chi_{\mathcal{D}_{1}})\text{PT}(1,0)\Omega_{1,0}(11/12)\bigg)\bigg|_{(Q_{k},m_{k})=(7,-13)}\\
&\phantom{++}=-\frac{1}{8}\left(435n^{(16)}_{7}+28n^{(15)}_{7}+n^{(14)}_{7}+14n^{(1)}_{1}\right)
\end{aligned}\end{equation}
which produces (after inserting the previously known $\Omega_{1,0}(11/12)=-2$) the modularity-predicted value of $3630304$ when we substitute in $n^{(16)}_{7}=-800$, $n^{(15)}_{7}=509856$, $n^{(14)}_{7}=-42970960$, and $n^{(1)}_{1}=40$.

\subsubsection{Elevating the genus expansion to $g=19$ using modularity predictions}
\vskip-5pt
After incorporating boundary data associated to the noncommutative resolution at $\varphi=\infty$, it was possible for us to solve the holomorphic anomaly equations up to genus 18. To reach genus 19 requires one additional boundary datum. This can be provided by exploiting $h_{1,\mu}(\tau)$. 

Let us attempt to compute $\Omega_{1,0}(-13/12)=173306$. Here $k_{\text{min}}=4$ and the correcting sum in \eqref{eq:Feyz} does not contribute. So one obtains 
\begin{equation}
\Omega_{1,0}(-13/12)=\frac{(-1)^{m_{k}+Q_{k}-\chi_{\mathcal{D}_{1}}}}{m_{k}+Q_{k}-\chi_{\mathcal{D}_{1}}}\text{PT}(Q_{k},m_{k})\bigg|_{(Q_{k},m_{k})=(8,-18)} = -\frac{1}{12}\left(780n^{(21)}_{8}+38n^{(20)}_{8}+n^{(19)}_{8}\right).
\end{equation}
Combined with the earlier modularity predictions $n^{(21)}_{8}=28$ and $n^{(20)}_{8}=3144$, demanding\\ $-\frac{1}{12}\left(780n^{(21)}_{8}+38n^{(20)}_{8}+n^{(19)}_{8}\right)=173306$ provides us with the new invariant
\begin{equation}
n^{(19)}_{8}=-2220984,
\end{equation}
enabling us to fix the holomorphic ambiguity at genus 19 and obtain the following genus 19 invariants by solving the holomorphic anomaly equations.

\begin{equation}
\small \begin{array}{c|l}
k & n^{(19)}_{k}\\\hline
7 & 0\\
8 & -2220984\\
9 & 51398626589728\\
10 & -23386223068288611014\\
11 & 3210739673838188311557248\\
12 & 896188658846395199963070873492466\\
13 & 32922373999268451806368611836552694718856\\
14 & 213838062464916676971578762018630673797615287281\\
15 & 460566145914971126941583825241805180394481288845814296\\
16 & 456136160533181423863385267098172396368639195142380190663524\\
17 & 252579732096891963573680297987733100434002153798637933942687308848\\
18 & 88830387805724373356306206500490932972665487604935304547491007940348472\\
19 & 21673005806661648938660377431276326558526061314963354310615176619531969754416\\
20 & 3910586357388688817664292095982346338504020671067177700592136847055602618014344240\\
21 & 547476218527295168942190246698681763317286335304595188536977858221416533703053378634336\\
22 & 61711648183921025814425994453359686945522053120066297548205714491361626879169009893268453947
\end{array}
\end{equation}

Even with the data $n^{(20)}_{8}=3144$, we are still in need of one more condition to obtain a genus 20 solution.

\section{Acknowledgements}
We thank Johanna Knapp and Boris Pioline for discussions. The work of the authors is partially supported
by NSFC grant 12471059. JM is supported by a Peking University Boya postdoctoral fellowship. This work has benefitted from the authors attending \textit{The
Unreasonable Effectiveness of Toric Geometry: Bridging Mathematics, Computation, and String
Theory} at the Erwin Schr{\"o}dinger International Institute for Mathematics and Physics. We are grateful to the Mainz Institute for Theoretical Physics (MITP) of the Cluster of Excellence PRISMA+ (Project ID 390831469) for hospitality and partial support. We also acknowledge hospitality from MATRIX Institute, Creswick. JM thanks the State Library of Western Australia.

\appendix

\newpage
\section{An orbifold that is almost $X_{\text{def}}$}\label{App:Orbifold}
\vskip-15pt
Consider once again the family of CICYs
\begin{equation}
\cicy{\mathbb{P}^{3}\\\mathbb{P}^{3}}{1&1&2\\1&1&2}^{h^{11=2}}.
\end{equation}
Members $Z'$ of this family are defined by three equations: 
\begin{equation}
L_{1}^{ij}u_{i}v_{j}=0,\quad L_{2}^{ij}u_{i}v_{j}=0,\quad Q^{ijkl}u_{i}u_{j}v_{k}v_{l},
\end{equation}
with complex numbers $L_{a}^{ij},\,Q^{ijkl}$. 

To obtain a family symmetric under $\tau:u_{i}\leftrightarrow v_{j}$, we impose $L_{a}^{ij}=L_{a}^{ji}$ and $Q^{ijkl}=Q^{klij}$. To count the fixed points, note that a fixed point must have $u_{i}=v_{i}$, so lie on the diagonal $\mathbb{P}^{3}\subset\mathbb{P}^{3}\times\mathbb{P}^{3}$. Such a fixed point must lie on the complete intersection of two quadratics and one quartic in $\mathbb{P}^{3}$: there are 16 such points for generic polynomials of these degrees.

Using mirror symmetry for complete intersections in toric varieties \cite{Hosono:1994ax}, the two-parameter mirror fundamental period for $Z'$ reads
\begin{equation}
\varpi^{(2)}_{0}(z_{1},z_{2})=\sum_{m_{1},m_{2}\geq0}\frac{(m_{1}+m_{2})!^{2}(2m_{1}+2m_{2})!}{m_{1}!^{4}\;m_{2}!^{4}}z_{1}^{m_{1}}z_{2}^{m_{2}}.
\end{equation}
Setting $z_{1}=z_{2}=z$, one obtains a period function
\begin{equation}
\varpi_{0}^{\text{def}}(z)=1+4z+108z^{2}+3280z^{3}+126700z^{4}+5355504z^{5}+...
\end{equation}
which is annihilated by the fourth order Calabi-Yau differential operator with AESZ label 18:
\begin{equation}
\mathcal{L}^{\text{AESZ18}}=\theta^{4}-4z(1+2\theta)^{2}\left(1+3\theta+3\theta^{2}\right)-16z^{2}(1+2\theta)(3+2\theta)(3+4\theta)(5+4\theta).
\end{equation}
There are at least two distinct integral structures for this operator, which we can relate to topological data of $Z'$. Members of this family of CICYs have triple intersection, second Chern, and Euler characteristic numbers that can be computed by adjunction. These are
\begin{equation}
\kappa_{111}^{(2)}=\kappa_{222}^{(2)}=2,\qquad \kappa_{112}^{(2)}=\kappa_{122}^{(2)}=6,\qquad \left(c_{2}^{(2)}\right)_{1}=\left(c_{2}^{(2)}\right)_{2}=44,\qquad \chi^{(2)}=-128.
\end{equation}
Frobenius periods $\varpi_{j}(z)$ killed by $\mathcal{L}^{\text{AESZ18}}$ have asymptotics $\varpi_{j}=\frac{1}{j!}\frac{1}{(2\pi\text{i})^{j}}\log(z)^{j}+O\left(\varphi\log(z)^{j}\right)$ as $z\rightarrow0$.

The first integral basis of solutions to $\mathcal{L}^{\text{AESZ18}}$ will be formed by taking the integral basis of the 2-parameter system for $Z'$'s mirror (see \cite[eq. 4.17]{Hosono:1994ax}, specialising to the symmetric locus $z_{1}=z_{2}=z$, and selecting the four distinct remaining periods (from the original 6). This gives an integral basis
\begin{equation}
\Pi^{\text{Specialisation}}(z)=\begin{pmatrix}
\frac{\chi^{(2)}\zeta(3)}{(2\pi\text{i})^{3}}&\frac{\left(c_{2}^{(2)}\right)_{1}+\left(c_{2}^{(2)}\right)_{2}}{24}
&0&\sum_{i,j,k}\kappa_{ijk}^{(2)}\\
\frac{\left(c_{2}^{(2)}\right)_{1}}{24} & 0 & -\sum_{j,k}\kappa_{1jk}^{(2)} & 0\\
1 & 0 & 0 & 0\\
0 & 1 & 0 & 0
\end{pmatrix}\begin{pmatrix}
\varpi_{0}(z)\\\varpi_{1}(z)\\\varpi_{2}(z)\\\varpi_{3}(z)
\end{pmatrix}
\end{equation}
which undergoes monodromy transformations $\Pi^{\text{Specialisation}}\mapsto N^{\text{Spec.}}_{z_{*}}\Pi^{\text{Specialisation}}$ upon continuation along contours enclosing the singularities $z_{*}$ of $\mathcal{L}^{\text{AESZ18}}$, with
\begin{equation}\begin{aligned}
N^{\text{Spec.}}_{0}&=
\begin{pmatrix}
1&-2&14&20\\
0&1&-10&-20\\
0&0&1&0\\
0&0&1&1
\end{pmatrix}
,\qquad N^{\text{Spec.}}_{-1/16}=\begin{pmatrix}
-7&-8&32&-32\\
4&5&-16&16\\
-2&-2&9&-8\\
-1&-1&4&-3
\end{pmatrix},\\
 N^{\text{Spec.}}_{1/64}&=\begin{pmatrix}
1&0&0&0\\
0&1&0&0\\
-1&0&1&0\\
0&0&0&1
\end{pmatrix}.
\end{aligned}
\end{equation}
Note that $\Pi^{\text{Specialisation}}$ is not obtained from the prepotential of a $h^{11}=1$ family.

The other integral basis that we comment on is
\begin{equation}
\Pi^{\text{Quotient}}(z)=\begin{pmatrix}
\frac{(\chi^{(2)}/2)\zeta(3)}{(2\pi\text{i})^{3}}&\frac{\left(\left(c_{2}^{(2)}\right)_{1}+\left(c_{2}^{(2)}\right)_{2}\right)/2}{24}
&0&\frac{1}{2}\sum_{i,j,k}\kappa_{ijk}\\
\frac{\left(\left(c_{2}^{(2)}\right)_{1}+\left(c_{2}^{(2)}\right)_{2}\right)/2}{24} & 0 & -\frac{1}{2}\sum_{i,j,k}\kappa_{ijk} & 0\\
1 & 0 & 0 & 0\\
0 & 1 & 0 & 0
\end{pmatrix}\begin{pmatrix}
\varpi_{0}(z)\\\varpi_{1}(z)\\\varpi_{2}(z)\\\varpi_{3}(z)
\end{pmatrix},
\end{equation}
for which the monodromy matrices in $\Pi^{\text{Quotient}}\mapsto N_{z_{*}}^{\text{Quot.}}\Pi^{\text{Quotient}}$ are
\begin{equation}
\begin{aligned}
N^{\text{Quot.}}_{0}&=\begin{pmatrix}
1&-1&7&10\\
0&1&-10&-20\\
0&0&1&0\\
0&0&1&1
\end{pmatrix},\qquad N^{\text{Quot.}}_{-1/16}=\begin{pmatrix}
-7&-4&16&-16\\
8&5&-16&16\\
-4&-2&9&-8\\
-2&-1&4&-3
\end{pmatrix},\\
 N^{\text{Quot.}}_{1/64}&=\begin{pmatrix}
1&0&0&0\\
0&1&0&0\\
-2&0&1&0\\
0&0&0&1
\end{pmatrix}.
\end{aligned}\end{equation}

The integral basis $\Pi^{\text{Quotient}}$ follows from an A-model prepotential, that of the $h^{11}=1$ family of Calabi-Yau threefolds $X_{\text{def}}$.
\begin{equation}
F_{0}^{\text{Quotient}}(t)=\frac{1}{2}F_{0}^{Z'}(t,t)=\frac{1}{2}\left(\frac{1}{(2\pi\text{i})^{3}}\sum_{i,j,k}\kappa_{ijk}^{(2)}t^{3}-\frac{1}{2\pi\text{i}}\frac{1}{24}\sum_{i}\left(c_{2}^{(2)}\right)_{i}t+\frac{\chi^{(2)}\zeta(3)}{(2\pi\text{i})^{3}}+O\left(\text{e}^{2\pi\text{i}\,t}\right)\right).
\end{equation}
The classical part of this (dropping the exponential terms) is that of a smooth 1-parameter Calabi-Yau threefold with topological data
\begin{equation}\label{eq:AESZ18_IB}
\kappa_{111}=\frac{1}{2}\sum_{i,j,k}\kappa_{ijk}^{(2)}=20,\qquad (c_{2})_{1}=\frac{1}{2}\left(\left(c_{2}^{(2)}\right)_{1}+\left(c_{2}^{(2)}\right)_{2}\right)=44,\qquad \chi=\frac{1}{2}\chi^{(2)}=-64,
\end{equation}
which is the data for $X_{\text{def}}$.

Perhaps curiously, note that the orbifold Euler characteristic \cite{Dixon:1985jw} of $Z'/\langle\tau\rangle$ equals
\begin{equation}
\chi_{\text{Orb}}(X_{\text{def}})=\chi_{\text{Orb}}\left(X^{(2)}_{\text{def}}/\mathbb{Z}_{2}\right)=\frac{1}{2}\left(-128+16+16+16\right)=-40.
\end{equation}
This number equals the Witten index for the NLSM probing the orbifold $Z'/\langle\tau\rangle$, but it does not equal the number $-64=\chi\left(Z'\right)/2=\chi(X_{\text{def}})$ that enters in the integral basis $\Pi^{\text{Quotient}}(z)$, which is presumably the degree-0 genus-0 Gromov-Witten invariant of the orbifold $Z'/\mathbb{Z}_{2}$.

A GLSM for the orbifold can be obtained by taking the two-parameter GLSM \eqref{eq:Zpglsm} for $Z'$ and replacing the gauge group $U(1)^{2}$ with $U(1)^{2}\rtimes\mathbb{Z}_{2}$. The resulting period obtained from the sphere partition function is, again, annihilated by AESZ18. It would be interesting to better understand topological strings probing such orbifolds.

We end with a comment on a non-integral basis, which shows that the universal cover of $X_{\text{def}}$ cannot have $h^{11}=1$. This basis is 

\begin{equation}
\Pi^{\text{Double}}(z)=\begin{pmatrix}
\frac{\chi^{(2)}\zeta(3)}{(2\pi\text{i})^{3}}&\frac{\left(c_{2}^{(2)}\right)_{1}+\left(c_{2}^{(2)}\right)_{2}}{24}
&0&\sum_{i,j,k}\kappa_{ijk}^{(2)}\\
\frac{\left(c_{2}^{(2)}\right)_{1}+\left(c_{2}^{(2)}\right)_{2}}{24} & 0 & -\sum_{i,j,k}\kappa_{ijk}^{(2)} & 0\\
1 & 0 & 0 & 0\\
0 & 1 & 0 & 0
\end{pmatrix}\begin{pmatrix}
\varpi_{0}(z)\\\varpi_{1}(z)\\\varpi_{2}(z)\\\varpi_{3}(z)
\end{pmatrix},
\end{equation}
which would follow from a prepotential
\begin{equation}
F_{0}^{\text{Double}}(t)=F_{0}^{Z'}(t,t)=\frac{1}{2}\left(\frac{1}{(2\pi\text{i})^{3}}\sum_{i,j,k}\kappa_{ijk}^{(2)}t^{3}-\frac{1}{2\pi\text{i}}\frac{1}{24}\sum_{i}\left(c_{2}^{(2)}\right)_{i}t+\frac{\chi^{(2)}\zeta(3)}{(2\pi\text{i})^{3}}+O\left(\text{e}^{2\pi\text{i}\,t}\right)\right).
\end{equation}
However, the monodromy matrices in this basis are non-integral: 
\begin{equation}\begin{aligned}
N^{\text{Double}}_{0}&=
\begin{pmatrix}
1&-1&14&20\\
0&1&-20&-40\\
0&0&1&0\\
0&0&1&1
\end{pmatrix}
,\qquad N^{\text{Double}}_{-1/16}=\begin{pmatrix}
-7&-4&32&-32\\
8&5&-32&32\\
-2&-1&9&-8\\
-1&-\frac{1}{2}&4&-3
\end{pmatrix},\\
N^{\text{Double}}_{1/64}&=\begin{pmatrix}
1&0&0&0\\
0&1&0&0\\
-1&0&1&0\\
0&0&0&1
\end{pmatrix}.
\end{aligned}\end{equation}

\section{Gopakumar-Vafa invariants for $X_{\text{def}}$}
\vskip-15pt
When we carry out the solution approach to topological string theory for $X_{\text{def}}$, which is a completely different computation to the one carried out for $\widetilde{Y}_{S}$ in this paper, we are able to solve up to genus 3 and obtain the following Gopakumar-Vafa invariants.

\begin{equation}\label{eq:aesz18GV}
\small \begin{array}{c|llll}
k & n^{0}_{k} & n^{(1)}_{k} & n^{(2)}_{k} & n^{(3)}_{k}\\\hline
1&80& 0& 0& 0\\
2&780& 28& 0& 0\\
3&7280& 2080& 0& 0\\
4&136000& 65457& -56& 0\\
5&2649664& 2377536& 2320& 0\\
6&63251780& 86435004& 1877348& 436\\
7&1602832880& 3238745280& 216326000& 770560\\
8&44099849920& 122895519697& 17631981560& 336041818\\
9&1269767675680& 4729844504640& 1210227342400& 62243643040\\
10&38204533370608& 183825466316272& 75227842885104& 7813023093576\\
11&1186844372028720& 7206221145148640& 4377443971973120& 785796858786464\\
12&37920587239855040& 284461904504725139& 243088662185871128& 68340887959327856\\
13&1239607129315488160& 11296003298907916480& 13036042178156286272& 5361810814116927968\\
14&41333306467904653540& 450838775880080086740& 680442282885234297840& 389489111597046739396
\end{array}
\end{equation}
We apply the same boundary conditions (C1,C2,C3) that we spell out for the $\widetilde{Y}_{S}$ computation in \sref{sect:fixing}. When implementing the conifold gap condition \eqref{eq:congap} we take $G_{1/64}=2$ and $G_{-1/16}=1$, accounting for two hypermultiplets becoming massless at $z=1/64$ (evidenced by the monodromy matrices given in \sref{App:Orbifold}). 

Instead of the regularity assumption (C4), that we apply for the computation of $\widetilde{Y}_{S}$'s topological string free energies, we observe that we must allow for irregular behaviour at $z=\infty$ when we perform the computation with AESZ18 to obtain GV invariants for $X_{\text{def}}$. 

We find that, with our choice of propagators, the ambguity can be put in the form
\begin{equation}
f^{(g)}(z)=\sum_{k=0}^{2g-2}b_{k}z^{k}+\frac{b^{-1/16}_{k}}{(1+16x)^{k}}+\frac{b^{1/64}_{k}}{(1-64x)^{k}},
\end{equation}
and we have sufficient boundary conditions to eliminate the ambiguity only up to genus 3. 

In expansions about $x=0$, where $x=\frac{1}{z}$, the genus-2 free energy $F_{2}^{X_{\text{def}}}$ is regular but the genus-3 free energy goes like $F_{g}^{X_{\text{def}}}\sim\frac{1}{x}$.

We defer a better understanding of the point $z=\infty$ to future work.

\section{Monodromy matrices for AESZ211}
Fix a Frobenius basis of periods about $\varphi=0$ by the asymptotics $\varpi_{j}(\varphi)=\frac{1}{j!}\frac{1}{(2\pi\text{i})^{j}}\log(\varphi)^{j}+O(\varphi\log(\varphi)^{j})$. Then form an integral basis associated to the mirror $\widetilde{Y}_{S}$ by forming
\begin{equation}
\Pi^{\widetilde{Y}_{S}}(\varphi)=\begin{pmatrix}
\frac{\chi\zeta(3)}{(2\pi\text{i})^{3}}&\frac{c_{2}}{24}&0&\kappa_{111}\\
\frac{c_{2}}{24}&0&-\kappa_{111}&0\\
1&0&0&0\\
0&1&0&0
\end{pmatrix}\varpi(\varphi).
\end{equation}
Upon circling the singularities where $\varphi=0$ or $1-8704\varphi+655367\varphi^{2}=0$, this transforms by monodromy matrices (which we obtain from numerics)
\begin{equation}\begin{aligned}
N^{\widetilde{Y}_{S}}_{0}&=\begin{pmatrix}
1& -1& 2& 1\\
0& 1& -1& -2\\
0& 0& 1& 0\\ 
0& 0& 1& 1
\end{pmatrix},\\
 N^{\widetilde{Y}_{S}}_{(17-12\sqrt{2})/256}&=\begin{pmatrix}
1& 0& 0& 0\\
0& 1& 0& 0\\
-1& 0& 1& 0\\ 
0& 0& 0& 1
\end{pmatrix}, \qquad N^{\widetilde{Y}_{S}}_{(17+12\sqrt{2})/256}&=\begin{pmatrix}
1& 0& 0& 0\\
-6& 1& 0& 4\\
-9& 0& 1& 6\\ 
0& 0& 0& 1
\end{pmatrix}.
\end{aligned}
\end{equation}

\newpage
\bibliographystyle{JHEP}
\bibliography{HK2013_BIB}

\end{document}